\documentclass[preprint,12pt]{elsarticle}
\usepackage{amssymb}
\usepackage{amsmath}
\usepackage{bm}
\usepackage{amsthm}
\theoremstyle{definition}
\newtheorem{dfn}{Definition}
\newtheorem{thm}{Theorem}
\newtheorem{lem}{Lemma}

\usepackage{color}
\usepackage{empheq}

\usepackage{lineno}
\journal{Nonlinear Physics D}
\begin{document}
\begin{frontmatter}

\title{Ballistic energy transport in lattice model with \(\mathcal{NP}\) symmetric cubic and quartic nonlinearities} 
\author{Hiroki Ono, Yusuke Doi, and Akihiro Nakatani} 
\affiliation{organization={Division of Mechanical Engineering, Graduate School of Engineering, The University of Osaka},
            addressline={2-1 Yamadaoka}, 
            city={Suita},
            postcode={565-0871}, 
            state={Osaka},
            country={Japan}}

\begin{abstract}
    Umklapp processes are a major source of thermal resistance in one-dimensional nonlinear lattices, and their elimination enables ballistic energy transport. 
    By imposing a continuous translational symmetry called \(\mathcal{NP}\) symmetry, it is possible to remove umklapp processes and provide a systematic framework for the construction of umklapp-free lattices (UFL)s. 
    The UFL proposed in a previous study exhibited a cubic long-range interaction that decayed as the inverse of the interparticle distance, yielding a divergent interaction potential in the thermodynamic limit. 
    To overcome this problem, we propose a new cubic–quartic UFL. 
    We find that the phonon group velocity decreases in almost all wave numbers as the cubic nonlinearity becomes stronger in the proposed UFL by deriving the dispersion relation.
    The molecular dynamics simulations show that the realization of ballistic transport in the proposed UFL is independent of the strength of the nonlinearity, whereas the thermal conductivity decreases with increase in the strength of cubic nonlinearity.
\end{abstract}

\end{frontmatter}

\section{Introduction}
%
Non-Fourier thermal transport is one of the most characteristic phenomena observed in phonon thermal transport at the lattice scale~\cite{lepri2023_rev}.
The thermal conductivity diverges as the system size increases in non-Fourier transport.
The divergence of thermal conductivity was first identified through numerical simulations~\cite{lepri1997} of the one-dimensional Fermi-Pasta-Ulam-Tsingou (FPUT)-\(\beta\) lattice~\cite{Lepri2026_review}, and several studies have attempted to reveal the size dependence of the thermal conductivity in nonlinear lattices~\cite{S.Lepri_1998,lepri2000,PhysRevLett.98.184301,PhysRevE.73.060201,Das2014,Mellet2015,ONORATO20231,takatsu2024,PhysRevE.68.056124}.
The size dependence of the thermal conductivity is classified by power-law scaling with the system size.
Focusing on the FPUT lattice, different exponent values have been reported.
The exponent \(1/3\) has been reported in many studies on the FPUT-\(\alpha\)~\cite{PhysRevE.73.060201}, FPUT-\(\beta\)~\cite{PhysRevLett.98.184301,Das2014} and FPUT-\(\alpha\beta\) lattices~\cite{PhysRevE.73.060201,Das2014}.
%
In addition, the exponents \(2/5\) has been also reported for the FPUT-\(\alpha\)~\cite{lepri2000} and FPUT-\(\beta\) lattices~\cite{S.Lepri_1998,Mellet2015,ONORATO20231,takatsu2024,PhysRevE.68.056124}.
%
This divergence of thermal conductivity has also been observed in numerical simulations~\cite{MARUYAMA2002193} and experiments~\cite{PhysRevLett.101.075903} on low-dimensional materials.
From a microscopic perspective, the propagation characteristics of phonons are closely related to non-Fourier thermal transport.
When a nonlinearity exists in the potential, phonons exchange their energies with each other.
Owing to the nonlinearity, energy is redistributed among the modes, sometimes through metastable states~\cite{tg2c-tmx9}.
Moreover, the spectral distributions of phonons exhibit broader peaks with decreasing lifetime~\cite{Liu_2021}.
Peierls~\cite{peierls1929} has pointed out that phonon interactions are classified as normal and umklapp processes in terms of the conservation law of crystal momentum.
Peierls has hypothesized that thermal resistance originates from umklapp processes.
This hypothesis has been supported for approximately one century.
Recently, a one-dimensional nonlinear lattice model, called the umklapp-free lattice (UFL), has been constructed~\cite{yoshimura2022,ONO2025135014}.
The UFL is a one-dimensional nonlinear lattice containing long-range interactions~\cite{bagchi2017thermal,bagchi2021,PhysRevE.111.054102}.
In the UFL, umklapp processes that do not involve zone boundary modes vanish because of the specific \(\mathcal{NP}\) symmetry in the Hamiltonian~\cite{yoshimura2023,Yoshimura2026}.
The observation of ballistic transport in the UFL is an important result of numerical calculations.
In ballistic transport, thermal conductivity is proportional to the system size.
The realization of ballistic transport partially verifies the hypothesis regarding the origin of thermal resistance.
Two types of UFLs have been proposed in previous studies~\cite{yoshimura2022,ONO2025135014}.
The first type includes only quartic nonlinearity (UFL-\(\beta\))~\cite{yoshimura2022}.
The other type (UFL-\(\alpha\beta_{\rm I}\)) is an extended model of UFL-\(\beta\) that incorporates cubic nonlinearity~\cite{ONO2025135014}.
The main motivation for UFL-\(\alpha\beta_{\rm I}\) is the generalization of the \(\mathcal{NP}\) symmetry and UFL.
However, the relationship between cubic and quartic nonlinearities in the UFL has not been well investigated.
This is mainly because the cubic nonlinear potential in UFL-\(\alpha\beta_{\rm I}\) violates additivity.
In addition, UFL-\(\alpha\beta_{\rm I}\) has a mathematical difficulty, as the energy per particles of UFL-\(\alpha\beta_{\rm I}\) may diverge with increasing system size.
In this paper, we propose a new type of UFL with cubic nonlinearity (UFL-\(\alpha\beta_{\rm II}\)).
The nonlinear potential of UFL-\(\alpha\beta_{\rm II}\) is constructed such that it exhibits \(\mathcal{NP}\) symmetry.
No umklapp processes occur in UFL-\(\alpha\beta_{\rm II}\) with assumption that zone boundary modes vanish, as in the previous UFLs.
The remarkable difference between UFL-\(\alpha\beta_{\rm II}\) and UFL-\(\alpha\beta_{\rm I}\) is that the long-range cubic nonlinearity decreases with the square of the distance between the particles and satisfies the additivity condition~\cite{CAMPA200957}.
Especially, we focus on the relationship between cubic and quartic nonlinearities and its effect on the phonon propagation properties.
The remainder of this paper is organized as follows:
Section 2 introduces the \(\mathcal{NP}\) symmetry.
The various forms of UFL are described in Section 3.
The approximate single-mode solution and dispersion relation are derived in Section 4.
Section 5 presents a nonequilibrium numerical simulation to show that UFL-\(\alpha\beta_{\rm II}\) supports ballistic transport.
Section 6 discusses the difference between UFL-\(\alpha\beta_{\rm II}\) and the other UFLs.
Finally, we conclude this paper in Section 7.
%

\section{\(\mathcal{NP}\) symmetry in lattice models}
%
\(\mathcal{NP}\) symmetry is a key concept in the construction of a UFL.
This symmetry represents the translational symmetry of nonlinear lattices~\cite{yoshimura2023} and guarantees the absence of umklapp processes.
Before presenting several variations of the UFL, we first review the definition of \(\mathcal{NP}\) symmetry in terms of the potential functions of the lattice models.
Consider a one-dimensional lattice consisting of \(N\) particles, described by the Hamiltonian
\begin{equation}
    \mathcal{H}(\bm{q}, \bm{p}) = \sum_{n\in \mathcal{N}} \frac{1}{2}p_n^2 + \Phi(\bm{q}), \label{eq:one-dimensionallattice}
\end{equation}
where \(\bm{q} = \left(q_{1}, q_{2}, \ldots, q_{N}\right)\) and \(\bm{p} = \left(p_{1}, p_{2},\ldots, p_{N}\right)\).
\(q_n\in\mathbb{R}\) and \(p_n\in\mathbb{R}\) are the displacement and linear momentum of the \(n\)-th particle, respectively. 
\(\mathcal{N} = \left\{1,2,\ldots, N\right\}\) is a set of positive integers and \(N\) is a multiple of \(4\).
\(\Phi: \mathbb{R}^{N}\rightarrow \mathbb{R}\) is a \(C^2\) potential function.
Periodic boundary conditions are applied. 
We introduce the complex normal mode coordinates \(Q_k, P_k \in \mathbb{C}\), \(k\in\mathcal{K}\), where \(\mathcal{K}=\left\{-N/2+1,\ldots, N/2\right\}\).
We consider the variable transformations\begin{align}
    q_n = \frac{1}{\sqrt{N}}\sum_{k\in \mathcal{K}} Q_k \exp\left(-\mathrm{i}\frac{2\pi n}{N}k\right), \label{eq:fourier_q} \\
    p_n = \frac{1}{\sqrt{N}}\sum_{k\in \mathcal{K}} P_k \exp\left(-\mathrm{i}\frac{2\pi n}{N}k\right), \label{eq:fourier_p} 
\end{align}
where \(n\in\mathcal{N}\), and \(\mathrm{i}\) is an imaginary unit.
Substituting Eqs.~\eqref{eq:fourier_q} and \eqref{eq:fourier_p} into Eq.~\eqref{eq:one-dimensionallattice}, the Hamiltonian~\eqref{eq:one-dimensionallattice} can be rewritten in terms of \(Q_k\) and \(P_k\) as follows:
\begin{equation}
    \mathcal{H}\left(\bm{Q}, \bm{P}\right) = \sum_{k\in\mathcal{K}}\frac{1}{2} P_k P_{-k} + \Phi(\bm{Q}), \label{eq:fourier_eom}
\end{equation}
where \(\bm{Q} = (Q_{-N/2+1}, \ldots, Q_{N/2})\), \(\bm{P} = \left(P_{-N/2+1}, \ldots, P_{N/2}\right)\).
We introduce the map \(\mathcal{T}_{\lambda}\) to define the \(\mathcal{NP}\) symmetry.
\begin{dfn}
\(\mathcal{T}_{\lambda}: \mathbb{C}^{N}\rightarrow \mathbb{C}^{N}\) is a map defined as follows:
\begin{empheq}[left={\mathcal{T}_{\lambda}: Q_{k} \mapsto \empheqlbrace}]{alignat=2}
&Q_k\exp\left(-\mathrm{i}k\lambda\right) \quad &\left(k\in\mathcal{K}\backslash \left\{N/2\right\}\right) \notag \\
&Q_k  \quad &(k = N/2), \notag
\end{empheq}
where \(\lambda \in\mathbb{R}\). 
\end{dfn}
The \(\mathcal{NP}\) symmetry is defined as follows. 
\begin{dfn}
The one-dimensional lattice~\eqref{eq:one-dimensionallattice} is called an \(\mathcal{NP}\) symmetric lattice when its potential function \(\Phi\) is invariant with respect to \(\mathcal{T}_{\lambda}\): \(\Phi(\mathcal{T}_{\lambda}\bm{Q}) = \Phi(\bm{Q})\) holds for any \(\lambda \in \mathbb{R}\) and any \(\bm{Q}\in\mathbb{C}^{N}\).
\end{dfn}
Note that the \(\mathcal{NP}\) symmetry gives rise to an additional conserved quantity given by~\cite{yoshimura2023} 
\begin{equation}
    \mathcal{I} = \sum_{k\in\mathcal{K}\backslash \left\{N/2\right\}} k\mathrm{Im}(P_k\bar{Q}_k).
\end{equation}
The UFL proposed in this paper is a non-momentum-conservation system.
However, the existence of the above conserved quantity may be closely related to the ballistic heat transport observed in Sec.~\ref{Sec4}.
%

\section{Variations of the UFL model}
%
%
UFL is a class of one-dimensional nonlinear lattices with potential functions satisfying the condition for \(\mathcal{NP}\) symmetry.
In previous studies, UFL-\(\beta\) was first proposed~\cite{yoshimura2022}, followed by its extension to UFL-\(\alpha\beta_{\rm I}\)~\cite{ONO2025135014}. 
However, the Hamiltonian of UFL-\(\alpha\beta_{\rm I}\) diverges in the thermodynamic limit, and additivity is violated.
This divergence originates from the long-range cubic interaction in UFL-\(\alpha\beta_{\rm I}\), where the strength of long-range cubic interaction decays inversely with the distance between the particles.
This long-range nature also makes it difficult to properly treat the boundary conditions in numerical simulations of UFL-\(\alpha\beta_{\rm I}\).
We propose UFL-\(\alpha\beta_{\rm II}\) to overcome these difficulties.
Additivity is guaranteed in UFL-\(\alpha\beta_{\rm II}\), making it a more suitable model than UFL-\(\alpha\beta_{\rm I}\) for investigating the relationship between umklapp processes and thermal transport.
Furthermore, as discussed in Sec.~\ref{sec:analysis} and \ref{app:B}, the equation of motion of UFL-\(\alpha\beta_{\rm II}\) is locally Lipschitz continuous.
Therefore, UFL-\(\alpha\beta_{\rm II}\) is mathematically more tractable than UFL-\(\alpha\beta_{\rm I}\). 
UFL-\(\alpha\beta_{\rm II}\) is described by the following Hamiltonian:\begin{align}
    H(\bm{q}, \bm{p}) =& \sum_{n=1}^{N} \frac{1}{2}p_n^2 + \sum_{n=1}^{N}\frac{1}{2} \left(q_{n+1} - q_n\right)^2 \notag \\
    +& \alpha\sum_{n=1}^{N}\sum_{r=1}^{N/2}\frac{1}{3}a_{r}\left[q_{n+r} - (-1)^r q_{n}\right]^3 \notag \\
    +& \beta\sum_{n=1}^{N}\sum_{r=1}^{N/2}\frac{1}{4}b_{r}\left[q_{n+r} - (-1)^r q_{n}\right]^4, \label{eq:pure_ufl_hml}
\end{align}
where \(\alpha > 0\) and \(\beta > 0\) denote the strengths of the cubic and quartic nonlinearities, respectively.
\(a_{r}\) and \(b_{r}\), \(r = 1, 2,\ldots, N/2\), are the coupling strengths between the \(r\)-th neighboring particles and are defined as follows:
\begin{equation}
    a_{r} = \frac{1 - (-1)^r}{2}\frac{\sin^2 \frac{\pi}{N}}{\sin^2 \frac{r\pi}{N}}, \quad \left(1 \leq r \leq \frac{N}{2}\right), \label{eq:ar}
\end{equation}
\begin{equation}
    b_r = \left\{
\begin{aligned}
    & \frac{\sin^2\frac{\pi}{N}}{\sin^2\frac{r\pi}{N}},
    \qquad &\left(1\le r\le \frac{N}{2}-1\right),\\
    & \frac{1}{2}\sin^2\frac{\pi}{N} \qquad &\left(r = \frac{N}{2}\right).
\end{aligned}\right.
\label{eq:br}
\end{equation}
Periodic boundary conditions are applied to the Hamiltonian~\eqref{eq:pure_ufl_hml}.
At the thermodynamic limit \(N \rightarrow \infty\), \(\lim_{N\rightarrow \infty} a_r = \left[1 - (-1)^r\right]/(2r^2)\) and \(\lim_{N\rightarrow \infty} b_r = 1/r^2\).
For \(\alpha = 0\), the Hamiltonian~\eqref{eq:pure_ufl_hml} is reduced to that of UFL-\(\beta\).
By substituting Eqs.~\eqref{eq:fourier_q} and \eqref{eq:fourier_p} into Eq.~\eqref{eq:pure_ufl_hml}, we obtain the Hamiltonian~\eqref{eq:pure_ufl_hml} in terms of \(Q_k\) and \(P_k\), as follows:
\begin{align}
    &H(\bm{Q}, \bm{P}) \notag \\
    =& \sum_{k\in \mathcal{K}} \frac{1}{2}P_k P_{-k} + \sum_{k\in \mathcal{K}} \frac{1}{2}\omega_k^2 Q_{k} Q_{-k} \notag \\
    +&\frac{8\alpha}{3\sqrt{N}}\sum_{k_1, k_2, k_3 \in \mathcal{K}} Q_{k_1} Q_{k_2} Q_{k_3}\mathcal{C}_{k_1, k_2, k_3}(\bm{a})\Delta(k_1 + k_2 + k_3) \notag \\
    +&\frac{4\beta}{N}\sum_{k_1, k_2, k_3, k_4 \in \mathcal{K}} Q_{k_1} Q_{k_2} Q_{k_3} Q_{k_4}\mathcal{Q}_{k_1, k_2, k_3, k_4}(\bm{b})\Delta(k_1 + k_2 + k_3 + k_4), \label{eq:normal_hamiltonian}
\end{align}
where \(\omega_k^2 = 4\sin^2 (\pi k/N)\), \(\bm{a} = (a_1, a_2,\ldots, a_{N/2})\), \(\bm{b} = (b_1, b_2,\ldots, b_{N/2})\), \begin{align}
    \mathcal{C}_{k_1, k_2, k_3}(\bm{a}) =& \sum_{r=1}^{N/4} a_{2r-1} c_{(2r-1)k_1}c_{(2r-1)k_2}c_{(2r-1)k_3} \notag \\
    +& \mathrm{i} \sum_{r=1}^{N/4} a_{2r} s_{2rk_1}s_{2rk_2}s_{2rk_3}, \label{eq:Acoeff} \\
    \mathcal{Q}_{k_1, k_2, k_3, k_4}(\bm{b}) =& \sum_{r=1}^{N/4} b_{2r-1} c_{(2r-1)k_1}c_{(2r-1)k_2}c_{(2r-1)k_3}c_{(2r-1)k_4} \notag \\
     +& \sum_{r=1}^{N/4} b_{2r}s_{2rk_1}s_{2rk_2}s_{2rk_3}s_{2rk_4}, 
\end{align}
\(c_{x} = \cos (x\pi/N), ~\ s_{x} = \sin (x\pi/N), ~\ x \in \mathbb{Z}\).
\(\Delta\) is the Dirac delta function.
Note that \(a_{2r} \equiv 0\) and the imaginary part of \(\mathcal{C}_{k_1, k_2, k_3}(\bm{a})\) vanishes.
In Eq.~\eqref{eq:normal_hamiltonian}, the restriction \(Q_{N/2} \equiv 0\) is assumed.
The \(\mathcal{NP}\) symmetry for the cubic nonlinear potential is discussed in Appendix A.
A previous study~\cite{yoshimura2022} have also revealed that the quartic nonlinear potential in Eq.~\eqref{eq:normal_hamiltonian} satisfies the condition of \(\mathcal{NP}\) symmetry. 
In \cite{ONO2025135014}, another variation of UFL (UFL-\(\alpha\beta_{\rm I}\)) has been proposed. 
The Hamiltonian of UFL-\(\alpha\beta_{\rm I}\) is given by
\begin{align}
    H(\bm{q}, \bm{p}) =& \sum_{n=1}^{N} \frac{1}{2}p_n^2 + \sum_{n=1}^{N} \frac{1}{2}\left(q_{n+1} - q_n\right)^2 \notag \\
    +& \alpha\sum_{n=1}^{N}\sum_{r=1}^{N/2}\frac{1}{3}a'_{r}\left(q_{n+r} - q_{n}\right)^3 \notag \\
    +& \beta\sum_{n=1}^{N}\sum_{r=1}^{N/2}\frac{1}{4}b_{r}\left[q_{n+r} - (-1)^r q_{n}\right]^4, \label{eq:another_ufl}
\end{align}
where
\begin{equation}
    a'_{r} = \frac{\pi\left[2 + (-1)^r\right]}{N\tan \frac{\pi r}{N}}.
\end{equation}
Periodic boundary conditions are also applied.
In the thermodynamic limit \(N \rightarrow \infty\), \(\lim_{N\rightarrow \infty} a'_r = \left[2 + (-1)^r\right]/r\).
The most significant difference between the cubic nonlinear potential in Eq.~\eqref{eq:another_ufl} and that of Eq.~\eqref{eq:pure_ufl_hml} lies in the spatial decay of the coupling constants.
In the thermodynamic limit, \(a'_{r}\) and \(a_{r}\) decay as \(1/r\) and \(1/r^2\), respectively.
%

\section{Approximate single-mode solution and dispersion relation of UFL-\(\alpha\beta_{\rm II}\)}\label{sec:analysis}
%
In Sec.~\ref{Sec4}, numerical simulations of UFL-\(\alpha\beta_{\rm II}\) for computing the thermal conductivity are presented.
The phonon spectrum energy density is characterized using the space-time Fourier spectrum.
Subsequently, we discuss the relationship between the phonon propagation properties and thermal conductivity.
Although the finite UFL-\(\alpha\beta_{\rm II}\) is considered in the numerical simulations, we use the coefficients \(a_r = \left[1 - (-1)^r\right]/(2r^2)\) and \(b_r = 1/r^2\) in the thermodynamic limit \(N\rightarrow \infty\) in the following analysis.
We focus on and derive the approximate single-mode solution and phonon dispersion relation of UFL-\(\alpha\beta_{\rm II}\) to compare the numerical results with the analytical results.
The Hamiltonian and equation of motion of UFL-\(\alpha\beta_{\rm II}\) (\(N\rightarrow \infty\)) are represented as follows:
\begin{align}
    H(\bm{q}, \bm{p}) =& \sum_{n=1}^{\infty} \frac{1}{2}p_n^2 + \sum_{n=1}^{\infty}\frac{1}{2}\left(q_{n+1} - q_n\right)^2 \notag \\
    +& \alpha\sum_{n=1}^{\infty}\sum_{r=1}^{\infty}\frac{1-(-1)^r}{6r^2}\left[q_{n+r} - (-1)^r q_{n}\right]^3 \notag \\
    +& \beta\sum_{n=1}^{\infty}\sum_{r=1}^{\infty}\frac{1}{4r^2} \left[q_{n+r} - (-1)^r q_{n}\right]^4, \label{eq:pure_ufl_hml_inf}
\end{align}
\begin{align}
    \dot{q}_n =& p_n, \label{eq:eom_fn_p} \\
    \dot{p}_n =& q_{n+1} - 2q_n + q_{n-1} \notag \\
    +& \alpha\sum_{r=1}^{\infty} \frac{1-(-1)^r}{2r^2}\left\{(-1)^r \left[q_{n+r} - (-1)^r q_n\right]^2 - \left[q_{n} - (-1)^r q_{n-r}\right]^2\right\}\notag \\
    +& \beta\sum_{r=1}^{\infty} \frac{1}{r^2}\left\{(-1)^r \left[q_{n+r} - (-1)^r q_n\right]^3 - \left[q_{n} - (-1)^r q_{n-r}\right]^3\right\}, \label{eq:eom_fn_q}
\end{align}
where \(n \in \mathbb{Z}\).
Note that Eq.~\eqref{eq:pure_ufl_hml_inf} is introduced as a formal Hamiltonian at this stage.
Let \(l^{\infty}(\mathbb{Z})\) denote the Banach space, equipped with the norm \(||\bm{x}||_{\infty} = \sup_{n\in\mathbb{Z}}|x_n|\) of the bounded real sequence \(\bm{x} = \left\{x_n\right\}_{n\in\mathbb{Z}}\).
We consider the Banach space \(\Omega = l^{\infty}(\mathbb{Z})\times l^{\infty}(\mathbb{Z})\) equipped with the norm as \(||\bm{z}||_{\Omega} = ||\bm{q}||_{\infty} + ||\bm{p}||_{\infty}\), \(\bm{z} = (\bm{q}, \bm{p})\in\Omega\).
We consider \(\Omega\) to be the phase space for Eqs.~\eqref{eq:eom_fn_p} and \eqref{eq:eom_fn_q}.
Then, the right-hand sides (RHS)s of Eqs.~\eqref{eq:eom_fn_p} and \eqref{eq:eom_fn_q} are locally Lipschitz continuous on \(\Omega\) (see Appendix B for details).
Therefore, the equation of motion is well defined as the differential equation on \(\Omega\).
They can be combined into a second-order equation, as follows:
\begin{align}
    \ddot{q}_n =& q_{n+1} - 2q_n + q_{n-1} \notag \\
    +& \alpha\sum_{r=1}^{\infty} \frac{1-(-1)^r}{2r^2}\left\{(-1)^r \left[q_{n+r} - (-1)^r q_n\right]^2 - \left[q_{n} - (-1)^r q_{n-r}\right]^2\right\}\notag \\
    +& \beta\sum_{r=1}^{\infty} \frac{1}{r^2}\left\{(-1)^r \left[q_{n+r} - (-1)^r q_n\right]^3 - \left[q_{n} - (-1)^r q_{n-r}\right]^3\right\}. \label{eq:eom_fn_ufl}
\end{align}
We assume an approximate single-mode solution of Eq.~\eqref{eq:eom_fn_ufl}.
\begin{equation}
    q_{n}(K,t) = Q_K(t) \exp \left(\mathrm{i}Kn\right) + Q_{-K}(t)\exp \left(-\mathrm{i}Kn\right) + Q_0(t), \label{eq:single_mode}
\end{equation}
where \(Q_{K}, Q_{-K} \in \mathbb{C}\), \(K \in (0, \pi]\) is a continuous wave number, and \(Q_K = \bar{Q}_{-K}\).
\(Q_{0} \in \mathbb{R}\) represents the displacement of the center of mass of UFL-\(\alpha\beta_{\rm II}\).
The parameter \(Q_{0}\) appears for the following reason:
Considering a uniform displacement \(q_{n} \equiv u\), the nonlinear potential \(\Psi(u)\) in Eq.~\eqref{eq:pure_ufl_hml_inf} reduces to
\begin{equation}
    \Psi(u) = \sum_{n=1}^{\infty} \sum_{r=1}^{\infty} \frac{1}{(2r-1)^2} \left(\frac{8}{3}\alpha u^3 + 4\beta u^4\right). \label{eq:add_potential}
\end{equation}
Eq.~\eqref{eq:add_potential} generates a constant force, which vanishes only when \(\beta \neq 0\) and \(\mathrm{d}\Psi(u)/\mathrm{d}u = 0\); this \(u\) is defined as \(u = 0, -\alpha/(2\beta)\).
By restricting  the wave number to \(K \in (\pi/2, \pi]\) and substituting Eq.~\eqref{eq:single_mode} into Eq.~\eqref{eq:eom_fn_ufl}, we obtain
\begin{align}
    &\left(\ddot{Q}_K + \omega_K^2 Q_K + 6\beta_K Q_K \left|Q_{K}\right|^2 + 6\beta_K Q_{0}^2 Q_K + 2\alpha_K Q_{0} Q_K\right)\mathrm{e}^{\mathrm{i}Kn} \notag \\
    &+\frac{1}{2}\left(\ddot{Q}_{0} + 2\alpha_K \left|Q_K\right|^2 + 12\beta_K Q_{0} \left|Q_K\right|^2 + \alpha\pi^2 Q_{0}^2 + 2\beta \pi^2 Q_{0}^3\right) + (\mathrm{c. c}) = 0, \label{eq:eom_fn_mode}
\end{align}
where \(\omega_K^2 = 4\sin^2(K/2)\), \(\alpha_K = \alpha\pi(\pi - K)\), and \(\beta_K = \beta\pi(\pi - K)\).
\((\mathrm{c. c})\) represents the complex conjugate.
Terms proportional to \(Q_{K}^2\mathrm{e}^{2\mathrm{i}Kn}\), \(Q_{K}^3\mathrm{e}^{3\mathrm{i}Kn}\) and their complex conjugates also appear but vanish under the restriction of \(K\in (\pi/2, \pi]\), as shown in Appendix C.
Because Eq.~\eqref{eq:eom_fn_mode} must be satisfied for an arbitrary \(n \in \mathbb{Z}\), the coefficients of the spatially independent and \(\mathrm{e}^{\pm \mathrm{i}Kn}\) terms must vanish separately.
Therefore, we obtain
\begin{align}
    &\ddot{Q}_K + \omega_K^2 Q_K + 6\beta_K Q_K \left|Q_{K}\right|^2 + 6\beta_K Q_{0}^2 Q_K + 2\alpha_K Q_{0} Q_K = 0, \label{eq:mode_k} \\
    &\ddot{Q}_{0} + 2\alpha_K \left|Q_K\right|^2 + 12\beta_K Q_{0} \left|Q_K\right|^2 + \alpha\pi^2 Q_{0}^2 + 2\beta \pi^2 Q_{0}^3 = 0. \label{eq:mode_center}
\end{align}
In the following discussion, it is assumed that \(Q_K\) represents a traveling solution, and \(Q_{0}\) is a time-independent constant.
\begin{align}
    &Q_K(t) = \frac{1}{2}A_0 \exp\left(-\mathrm{i}\omega t\right), \label{eq:traveling} \\
    &Q_{0} \equiv -\frac{\alpha}{2\beta}, \label{eq:center_dis}
\end{align}
where \(A_0 \in \mathbb{R}\) and \(\omega \in \mathbb{R}\) denote the amplitude and angular frequency of \(Q_{K}\), respectively.
We assume that \(Q_0 \equiv -\alpha/(2\beta)\).
The numerical results in Sec.~\ref{Sec4} show that the time-averaged particle positions are shifted in the negative direction.
It should also be emphasized that the assumption of \(Q_0\) holds only when \(A_0 \ll \alpha/(2\beta)\).
Since the magnitude of \(A_0\) depends on the temperature, the validity of Eq.~\eqref{eq:center_dis} also depends on the temperature.
In the following numerical simulation, the thermostat is set to a fixed temperature.
Therefore, the deviation between the theoretical solution~\eqref{eq:center_dis} and the numerical solution of \(Q_{0}\) increases as \(\alpha/(2\beta)\) decreases.
By substituting Eqs.~\eqref{eq:traveling} and \eqref{eq:center_dis} into Eq.~\eqref{eq:mode_k}, we obtain the approximate dispersion relation of the UFL-\(\alpha\beta_{\rm II}\):
\begin{equation}
    \omega(K) = \sqrt{\omega_K^2 + \frac{3}{2}\pi \beta A_0^2\left(\pi - |K|\right) + \frac{1}{2}\frac{\alpha^2}{\beta}\pi \left(\pi - |K|\right)}. \label{eq:dis_relation}
\end{equation}
For \(K\in(0,\pi/2]\), Eq.~\eqref{eq:dis_relation} is used as the approximation.
As the dispersion relation is an even function with respect to \(K\), Eq.~\eqref{eq:dis_relation} can be extended to a negative wave number \(K\in[-\pi, 0]\).
The effect of the cubic nonlinearity appears as a term that includes \(\alpha^2/\beta\).
It should be noted that when \(\alpha=0\), Eq.~\eqref{eq:dis_relation} reduces to the dispersion relation of UFL-\(\beta\)~\cite{yoshimura2022}.
%

\section{Nonequilibrium numerical simulations}\label{Sec4}
In this section, we perform nonequilibrium numerical simulations to investigate the system-size dependence of the thermal conductivity and numerically describe the dispersion relation of UFL-\(\alpha\beta_{\rm II}\).
UFL-\(\alpha\beta_{\rm II}\) consisting of \(N\) particles is connected to two Langevin thermostats, each containing \(n_0\) particles, at the two ends.
The temperatures of the left and right thermostats are set to \(T_{\mathrm{H}}\) and \(T_{\mathrm{L}}\), respectively, with \(T_{\mathrm{H}} > T_{\mathrm{L}}\).
Fixed boundary conditions are imposed at both ends of the lattice.
The equations of motion used in the numerical simulations are given as follows:\begin{align}
    \ddot{q}_n =& q_{n+1} - 2q_n + q_{n-1} \notag \\
    +& \alpha\sum_{r=1}^{R} \frac{1-(-1)^r}{2r^2}\left\{(-1)^{r} \left[q_{n+r} - (-1)^r q_n\right]^2 - \left[q_{n} - (-1)^r q_{n-r}\right]^2\right\}\notag \\
    +& \beta\sum_{r=1}^{R} \frac{1}{r^2}\left\{(-1)^{r} \left[q_{n+r} - (-1)^r q_n\right]^3 - \left[q_{n} - (-1)^r q_{n-r}\right]^3\right\} \label{eq:eom_tr_ufl}
\end{align}
for \(n \in I\), and \begin{align}
 \ddot{q}_n =& q_{n+1} - 2q_n + q_{n-1} - \gamma \dot{q}_n + \zeta_n(t) \notag \\
      +& \alpha\sum_{r=1}^{R} \frac{1-(-1)^r}{2r^2}\left\{(-1)^{r}\left[q_{n+r} - (-1)^r q_n\right]^2 - \left[q_{n} - (-1)^r q_{n-r}\right]^2\right\}\notag \\
    +& \beta\sum_{r=1}^{R} \frac{1}{r^2}\left\{(-1)^{r}\left[q_{n+r} - (-1)^r q_n\right]^3 - \left[q_{n} - (-1)^r q_{n-r}\right]^3\right\} \label{eq:eom_lngevin}
\end{align}
for \(n \in I_{\mathrm{H}}\cup I_{\mathrm{L}}\), where \(I = \left\{n_0 + 1, \ldots, n_0 + N\right\}\) is the set of indices for the UFL-\(\alpha\beta_{\rm II}\), and \(I_{\mathrm{H}} = \left\{1, 2,\ldots, n_0\right\}\) and \(I_{\mathrm{L}} = \left\{N + n_0 + 1, \ldots, N + 2n_0\right\}\) are the sets of indices for the high and low temperature Langevin thermostats, respectively.
In the numerical simulations, the long-range interactions are truncated to include only a finite number \(R\) of couplings.
The factor \(R \in \mathbb{Z}\) represents the truncation length of long-range interactions.
Extensive coupling is used in these simulations~\cite{iubini2018}, and the size of the thermostats \(n_0\) is given as \begin{empheq}[left={n_0=\empheqlbrace}]{alignat=2}
\left[\frac{N}{16}\right]_{\mathrm{f}} & \quad (N < 16R) \\
R & \quad (\mathrm{otherwise}),
\end{empheq}
where \([\cdot]_{\mathrm{f}}\) denotes the floor function.
The effect of the Langevin thermostats is represented by \(-\gamma\dot{q}_n + \zeta _n(t)\), where \(\gamma > 0\) is the damping constant and \(\zeta_n(t)\) is the Gaussian white noise satisfying
\begin{align}
    &\langle \zeta_n(t) \rangle = 0, \label{eq:average} \\
    &\langle \zeta_n(t_1)\zeta_m(t_2) \rangle = 2\gamma T\delta_{n, m} \Delta(t_1 - t_2), \label{eq:var}
\end{align}
where \(\langle\cdot\rangle\) is the ensemble average over the realization of \(\zeta_n(t)\); \(\delta_{n,m}\) is the Kronecker delta function; and \(\Delta\) is the Dirac delta function.
The parameter \(T\) is \(T_{\mathrm{H}}\) or \(T_{\mathrm{L}}\) depending on whether the particle \(n\) is coupled to the left or right thermostat, respectively.
The thermal conductivity of the truncated UFL-\(\alpha\beta_{\rm II}\) is computed from the heat fluxes at the boundaries.
The heat flux \(J_{\mathrm{H}}\), which corresponds to the energy inflow from the left thermostat to the \((n_0+1)\)-th particle per unit of time, is given by
\begin{equation}
    J_{\mathrm{H}} = \left<\dot{q}_{n_0+1} \sum_{i \in I_{\mathrm{H}}} F_{i, n_0+1} \right>_{\tau}, \label{eq:outflow}
\end{equation}
where \(\langle X \rangle_{\tau}\) is the time average of an arbitrary physical quantity \(X(t)\) over a sufficiently long time interval \(\tau\), defined by
\begin{equation}
    \langle X \rangle_{\tau} = \frac{1}{\tau}\int_{0}^{\tau} X(t) \mathrm{d}t. \label{eq:longtime_ave}
\end{equation}
The quantity \(F_{i, j}\) denotes the force acting from the \(i\)-th to \(j\)-th particles.
The heat flux \(J_{\mathrm{L}}\), corresponding to the energy outflow from the \((n_0+N)\)-th particle to the right thermostat per unit time, is given by
\begin{equation}
    J_{\mathrm{L}} = -\left<\dot{q}_{n_0+N}\sum_{i\in I_{\mathrm{L}}} F_{i, n_0+N}\right>_{\tau}. \label{eq:inflow}
\end{equation}
The thermal conductivity \(\kappa\) is defined as follows:
\begin{equation}
    \kappa = \frac{1}{2}\frac{J_{\mathrm{H}} + J_{\mathrm{L}}}{T_{\mathrm{H}} - T_{\mathrm{L}}}N. \label{eq:kappa}
\end{equation}
Eqs.~\eqref{eq:eom_tr_ufl} and \eqref{eq:eom_lngevin} are numerically integrated by using the velocity Verlet scheme with the time step \(\Delta t = 0.025\) for four cases \((\alpha, \beta) = (0.01, 0.01)\), \((0.1, 0.01)\), \((0.01, 0.1)\), and \((0.1, 0.1)\).
After confirming that the system reaches a nonequilibrium steady state where \(|J_{\mathrm{H}}| = |J_{\mathrm{L}}|\) holds, \(J_{\mathrm{H}}\) and \(J_{\mathrm{L}}\) are computed \(10^7\) times at every 20 (the cases \((\alpha, \beta) = (0.01, 0.01), (0.01, 0.1), (0.1, 0.1)\)) and 100 (the case \((\alpha, \beta) = (0.1, 0.01)\)) steps.
The effective thermal conductivity \(\kappa\) is obtained by using the averages of \(J_{\mathrm{H}}\) and \(J_{\mathrm{L}}\).
As discussed later, the phonon group velocity in the case \((\alpha, \beta) = (0.1, 0.01)\) is much smaller than that in the other cases.
This implies that the correlations decay very slowly.
Therefore, a longer simulation time is required to obtain the effective thermal conductivity for the case \((\alpha, \beta) = (0.1, 0.01)\).
The system-size dependence of \(\kappa\) is characterized by the power law \begin{equation}
    \kappa \propto N^{c}, \quad 0 \leq c \leq 1. \label{eq:sizedependence}
\end{equation}
For ballistic transport, the exponent \(c\) is equal to unity.
The truncated UFL-\(\alpha\beta_{\rm II}\) does not strictly satisfy the \(\mathcal{NP}\) symmetric condition, and umklapp processes are allowed.
However, the long-range interactions in UFL-\(\alpha\beta_{\rm II}\) rapidly decay with distance.
Therefore, the effect of truncation on the \(\mathcal{NP}\) symmetry is expected to be small, and most umklapp processes are strongly suppressed, even in the truncated UFL-\(\alpha\beta_{\rm II}\).
In the following numerical analysis, we introduce the local exponent \(c_{N}\) as a function of \(N\).
\(c_{N}\) is calculated by using three points; \(N\) and its two neighboring points.
The parameters are set as \(\gamma = 0.2\), \(T_{\mathrm{H}} = 1.2\), and \(T_{\mathrm{L}} = 0.8\).
The following system sizes are considered: \(N = 100\), \(200\), \(400\), \(1000\), \(2000\), \(4000\), \(10000\), \(20000\), \(40000\), \(100000\), and \(200000\).
The truncation length \(R\) is fixed at \(R = 200\) except for the case \(N=100\).
When \(N=100\), \(R\) is fixed at \(R=100\). 
The time-series of \(q_n\) is additionally obtained to numerically characterize the phonon spectrum for the lattice size \(N=4096\).
After the system reaches a nonequilibrium steady state, \(q_n\), \(n\in\mathcal{N}_{\mathrm{d}}\) is recorded at each step over \(3.0 \times 10^5\) steps, where \(\mathcal{N}_{\mathrm{d}} = \left\{n_0 + N/2 - 511, \ldots, n_0 + N/2 + 512\right\}\).
The time-series data are used to compute the space-time Fourier spectrum defined as follows:\begin{equation}
    S(k,\omega) = \frac{1}{\sqrt{\tau}}\int_{0}^{\tau}Q_{k,\mathrm{part}}(t)\mathrm{e}^{-\mathrm{i}\omega t}\mathrm{d}t,
\end{equation}
where \(Q_{k, \mathrm{part}}(t)\) is the complex normal mode obtained by the Fourier transformation of \(q_{n}, ~\ n\in\mathcal{N}_{\mathrm{d}}\).
\(Q_{k, \mathrm{part}}(t)\) represents the mode amplitude of the wave number \(k\).
\(\tau\) is a time interval. 
Note that \(k\) is an integer.
\begin{figure}[ht]
\centering
\includegraphics[width = 0.7\linewidth]{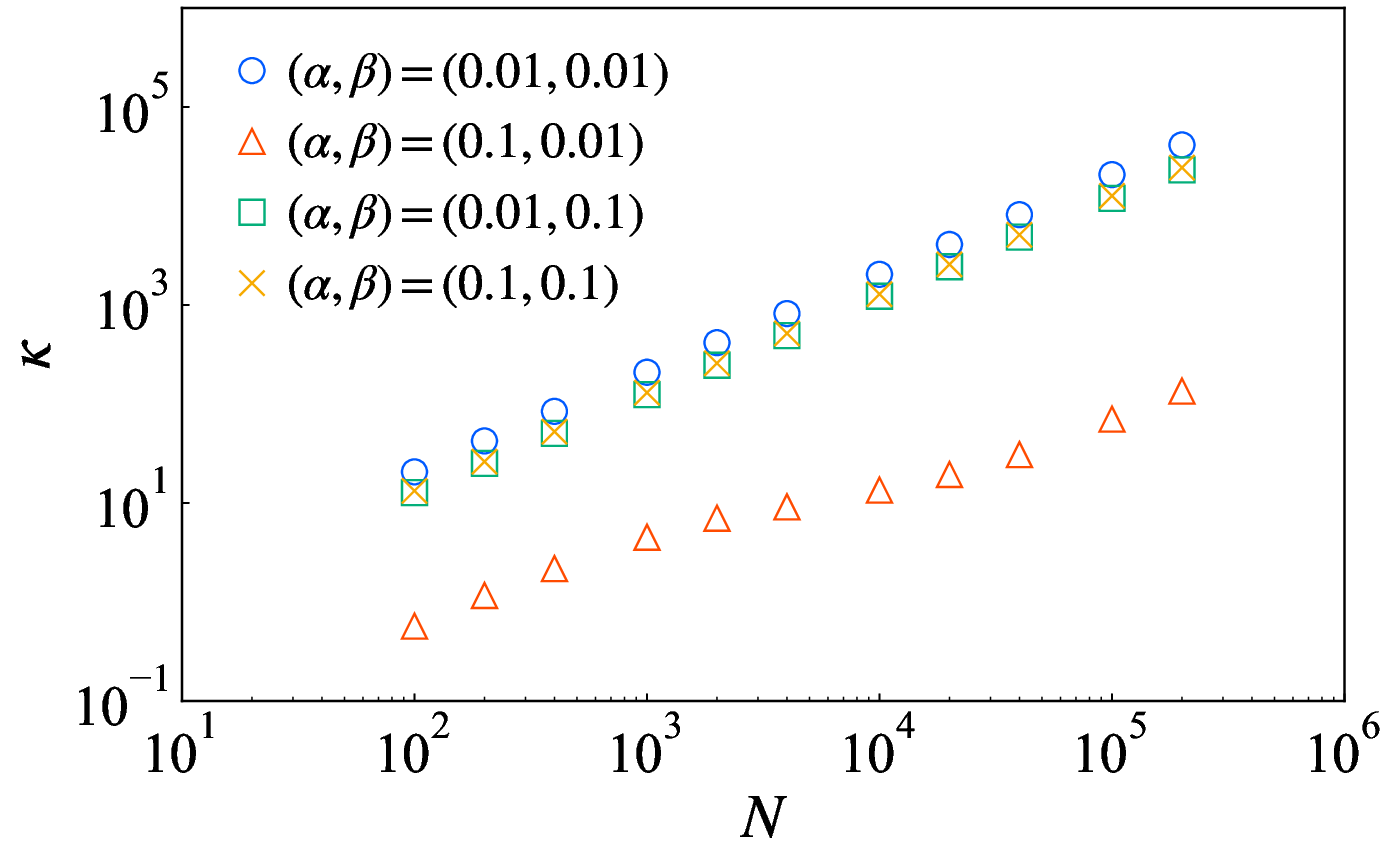}
\caption{\(N\) dependence of thermal conductivity \(\kappa\). Four sets of nonlinear factors are considered: \((\alpha,\beta) = (0.01, 0.01), (0.1, 0.01), (0.01, 0.1)\), and \((0.1, 0.1)\).}
\label{fig:noneq}
\end{figure}
\begin{figure}[ht]
\centering
\includegraphics[width=0.7\linewidth]{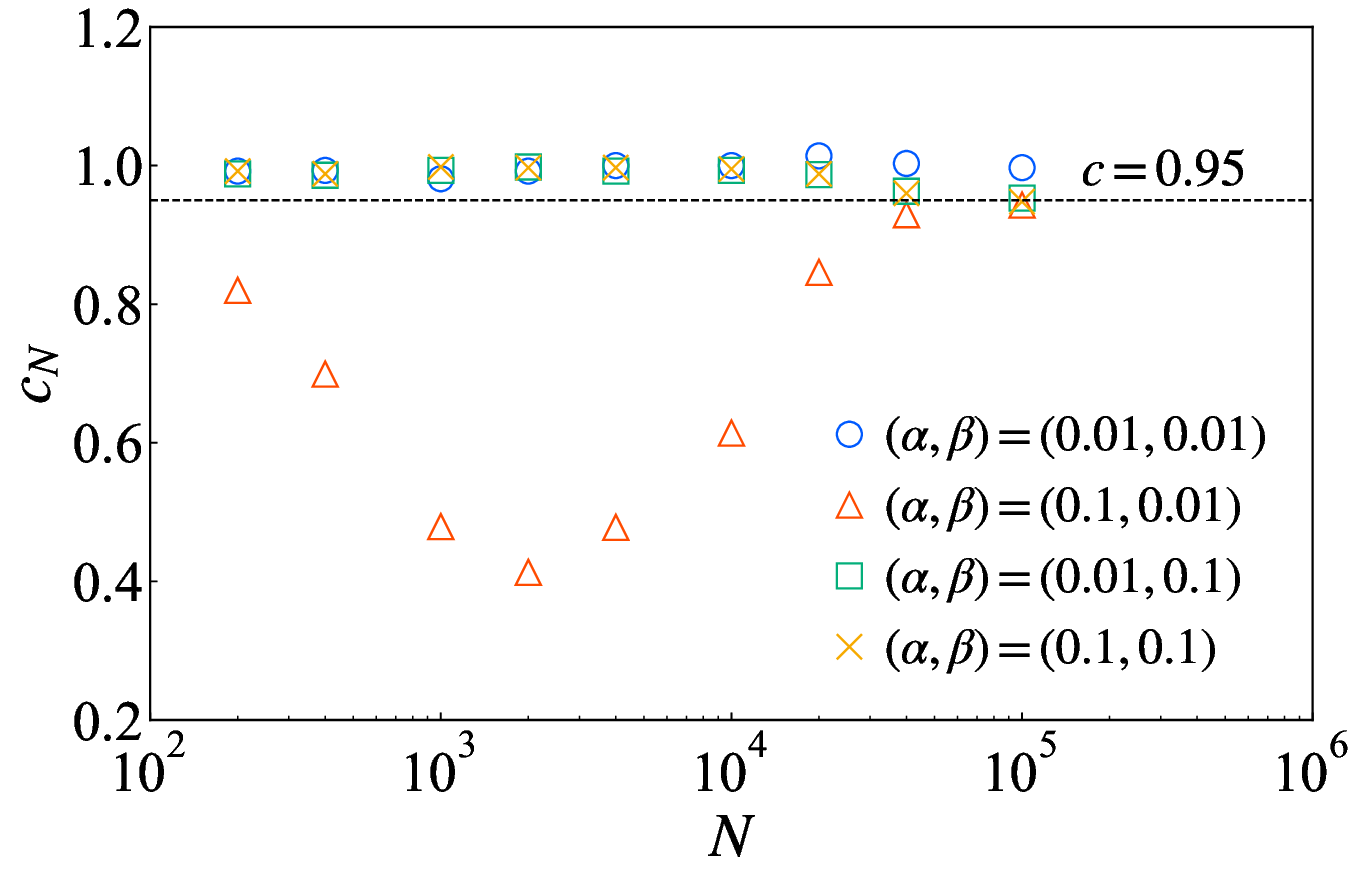}
\caption{Variation in the local exponent \(c_{N}\). The black dashed line corresponds to \(c_{N} = 0.95\).}
\label{fig:exponent}
\end{figure}
The thermal conductivities \(\kappa\) of UFL-\(\alpha\beta_{\rm II}\) for different system sizes \(N\) are shown in Fig.~\ref{fig:noneq}.
The system-size \(N\) dependence of \(\kappa\) is characterized by the exponent \(c\) using the power-law relation \(\kappa \propto N^c\).
Four types of truncated UFL-\(\alpha\beta_{\rm II}\) are considered with the parameter sets \((\alpha, \beta) = (0.01, 0.01), (0.1, 0.01), (0.01, 0.1)\), and \((0.1, 0.1)\).
For a fixed system size \(N\), the thermal conductivity \(\kappa\) strongly depends on the nonlinear parameters \(\alpha\) and \(\beta\). 
In particular, \(\kappa\) tends to decrease with increase in \(\alpha\).
For \((\alpha, \beta) = (0.1, 0.01)\), \(\kappa\) is approximately one to two order of magnitude smaller than those in the other three cases.
The variation in the local exponent \(c_{N}\) is shown in Fig.~\ref{fig:exponent}.
In the four cases \((\alpha,\beta) = (0.01, 0.01), (0.1, 0.01), (0.01, 0.1)\), and \((0.1, 0.1)\), \(c_{N} = 0.99, 0.94, 0.95\), and \(0.95\), respectively, at \(N = 100000\).
A value of \(c_{N}\) close to unity indicates that ballistic transport is sustained in the truncated UFL-\(\alpha\beta_{\rm II}\) for system sizes up to \(N = 200000\). 
For \((\alpha, \beta) = (0.1, 0.01)\), the exponent \(c\) gradually decreases to \(N = 2000\) and then starts to increase.
\begin{figure}[ht]
\centering
\includegraphics[width = 0.7\linewidth]{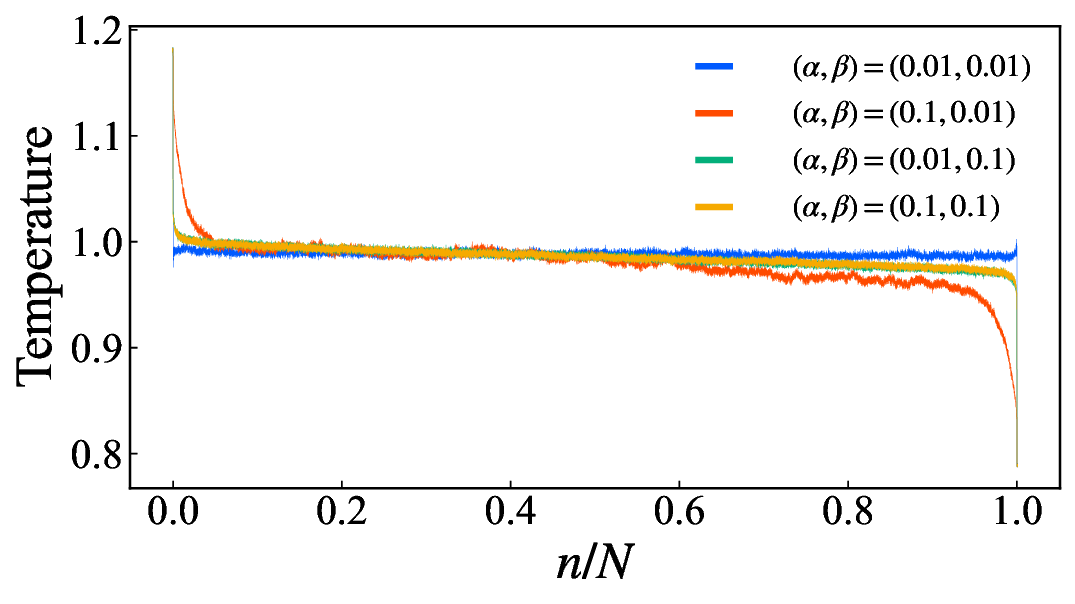}
\caption{Temperature profile vs. \(n/N\) for the all truncated UFL-\(\alpha\beta_{\rm II}\).}
\label{fig:tempdist}
\end{figure}
The spatial temperature profile of the truncated UFL-\(\alpha\beta_{\rm II}\) with \(N = 200000\) is shown in Fig.~\ref{fig:tempdist}, where \(n=1,2,\ldots, N\) denotes the site index.
The local temperature \(T_n\) is calculated using the time-averaged kinetic energy \(T_n = \langle p_n^2\rangle_{\tau}\).
Except for the case \((\alpha, \beta) = (0.1, 0.01)\), nearly flat temperature profiles are observed, providing further evidence of ballistic transport in the truncated UFL-\(\alpha\beta_{\rm II}\).
For \((\alpha, \beta) = (0.1, 0.01)\), the temperature varies gradually near both ends of the lattice.
As discussed below, this behavior is associated with a reduced phonon group velocity.
\begin{figure}[ht]
\centering
\includegraphics[width = 0.7\linewidth]{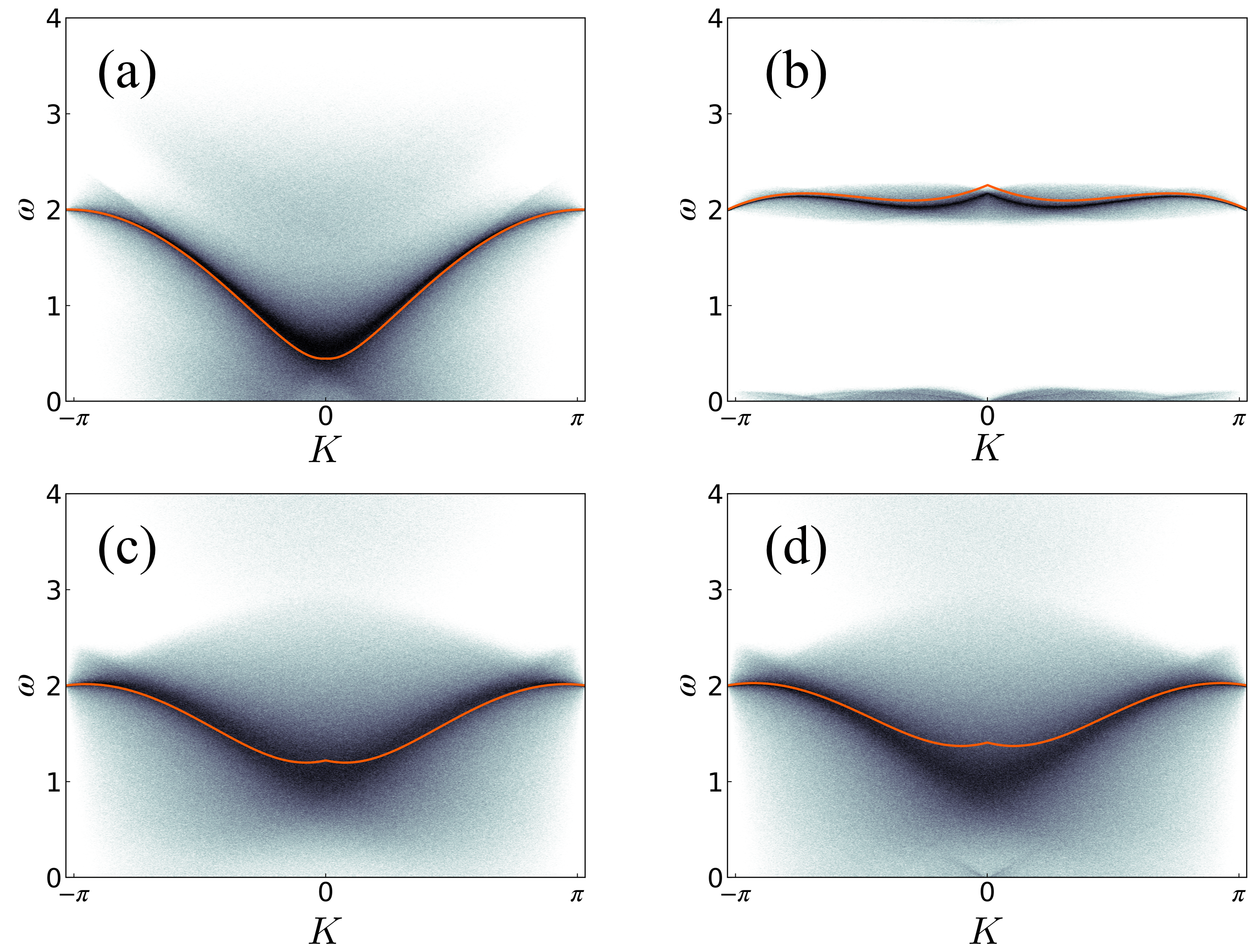}
\caption{Space-time Fourier spectrum of the steady thermal transport in the truncated UFL-\(\alpha\beta_{\rm II}\) with parameter sets \((\alpha,\beta) = (a)~\ (0.01, 0.01), (b)~\ (0.1, 0.01), (c)~\ (0.01, 0.1)\), and (d)~\ \((0.1, 0.1)\). The red curves show the dispersion relations described by Eq.~\eqref{eq:dis_relation}.}
\label{fig:disp}
\end{figure}
The space-time Fourier spectra of \(|S(k,\omega)|^2\) for the cases \((\alpha,\beta) = (0.01, 0.01)\), \((0.1, 0.01)\), \((0.01, 0.1)\), and \((0.1, 0.1)\) are shown in Fig.~\ref{fig:disp}.
The value of \(|S(k,\omega)|^2\) is presented in black, and the analytical dispersion relations are given by Eq.~\eqref{eq:dis_relation}, corresponding to the red curves in Fig.~\ref{fig:disp}.
Although Eq.~\eqref{eq:dis_relation} is derived for wave numbers in the interval \(|k|\in(\pi/2, \pi]\) and is used only as an approximation for \(|k|\in [0, \pi/2]\), the analytical red curve agrees with the peak of \(|S(k,\omega)|^2\). 
Fig.~\ref{fig:disp} also shows the broadening of the phonon spectra around the dispersion curves, indicating the effect of the nonlinearity.
\begin{figure}[ht]
\centering
\includegraphics[width = 0.7\linewidth]{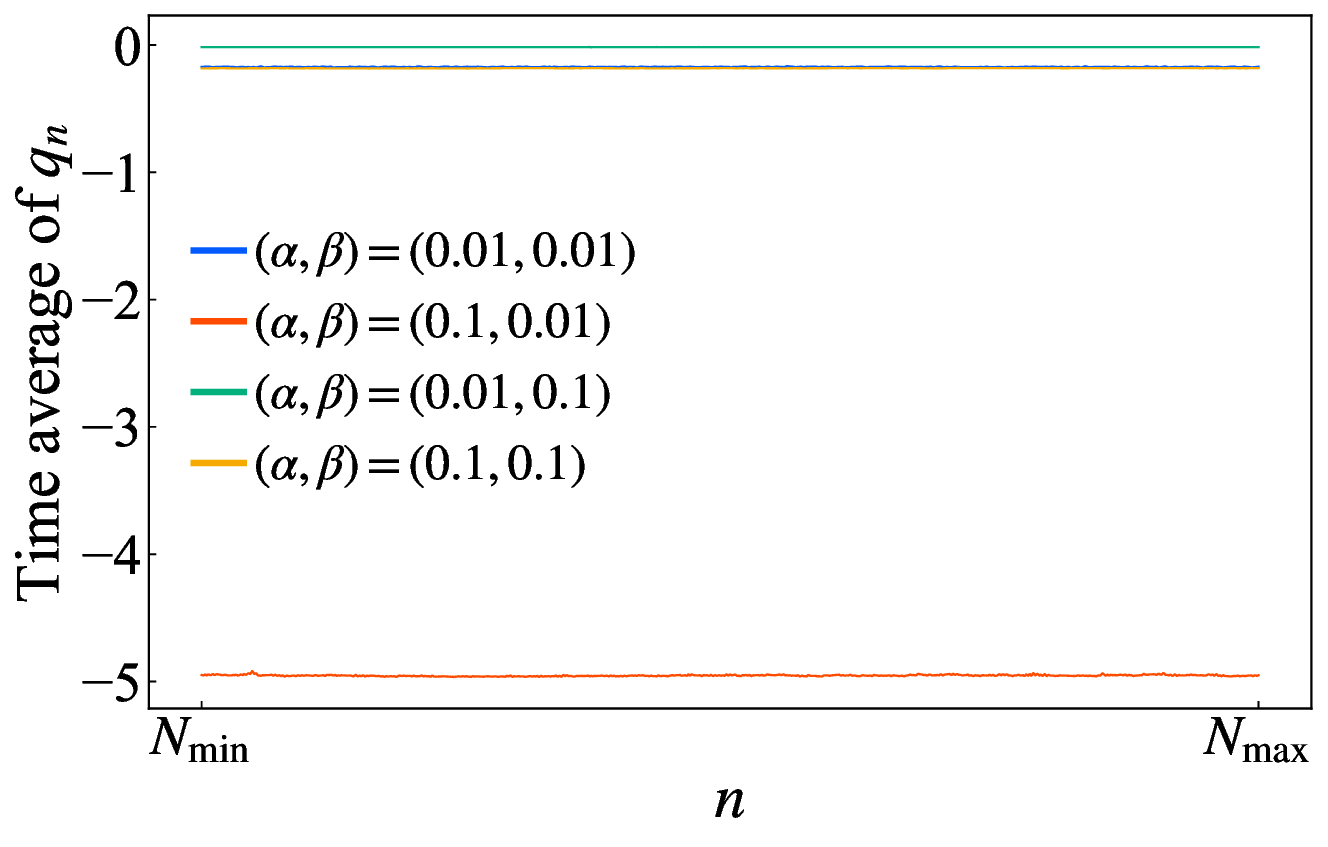}
\caption{Time average of \(q_n, n\in\mathcal{N}_{\mathrm{d}}\). \(N_{\mathrm{max}}\) and \(N_{\mathrm{min}}\) are defined as \(\max \mathcal{N}_{\mathrm{d}}\) and \(\min \mathcal{N}_{\mathrm{d}}\), respectively.}
\label{fig:heisin}
\end{figure}
From the derivation of Eq.~\eqref{eq:dis_relation}, we assume that the particles shift by \(Q_0 = -\alpha/(2\beta)\).
Fig.~\ref{fig:heisin} presents the average of the time-series \(q_n, n\in\mathcal{N}_{\mathrm{d}}\) for each \(n\).
In the numerical simulation, fixed boundary conditions are imposed and the long-range interactions are truncated.
Furthermore, the assumption of Eq.~\eqref{eq:center_dis} is violated when \(A_0 \ll \alpha/(2\beta)\) is not satisfied.
In this numerical simulation, the magnitude of \(A_0\) is related to the kinetic energy and local temperature of each particle.
Therefore, a deviation exists between the numerical results and Eq.~\eqref{eq:center_dis}.
However, it is important that the particles in UFL-\(\alpha\beta_{\rm II}\) remain consistently displaced in the negative direction.
\begin{figure}[ht]
\centering
\includegraphics[width = 0.7\linewidth]{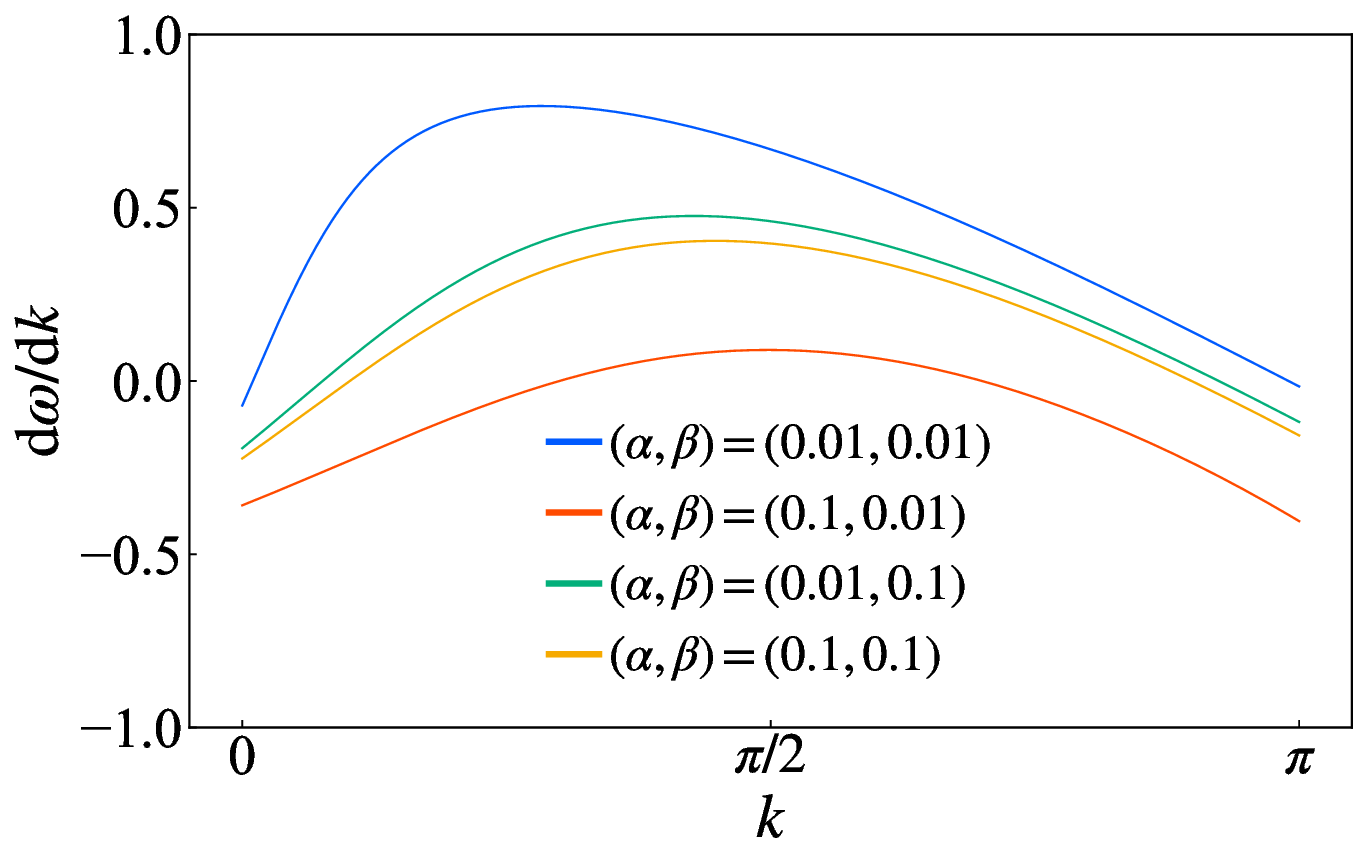}
\caption{Phonon group velocity in UFL-\(\alpha\beta_{\rm II}\). Four curves are plotted by numerically differentiating Eq.~\eqref{eq:dis_relation}.}
\label{fig:velocity}
\end{figure}
When comparing Fig.~\ref{fig:disp} (c) with Fig.~\ref{fig:disp} (d), the dispersion relations show little change with increase in \(\alpha\).
The phonon group velocities \(\mathrm{d}\omega/\mathrm{d}k\) exhibit similar values for these two cases, as shown by the green and yellow curves in Fig.~\ref{fig:velocity}.
In contrast, a comparison of Fig.~\ref{fig:disp} (a) and Fig.~\ref{fig:disp} (b) shows that the phonon group velocity decreases significantly with increase in \(\alpha\), as shown by the blue and red curves in Fig.~\ref{fig:velocity}.
This result suggests that the reduction in \(\kappa\) from \((\alpha, \beta) = (0.01, 0.01)\) to \((0.1, 0.01)\) is associated with a reduction in the  phonon group velocity, caused by the increase in cubic nonlinearity.
The decrease in the phonon group velocity can be understood from Eq.~\eqref{eq:dis_relation}. 
When \(\beta\) is small, the contribution of \(\alpha^2/\beta\) becomes dominant as \(\alpha\) increases, resulting in a substantial modification of the dispersion relation and reduction in the phonon group velocity.
Therefore, if the cubic nonlinearity is sufficiently strong relative to the quartic nonlinearity, the phonon group velocity is significantly reduced.
In the case \((\alpha, \beta) = (0.1, 0.01)\), phonons hardly appear to propagate.
This reduction in the group velocity generates a gradual reduction in the temperature profile at both ends.
Here, we stress that this temperature profile is not related to the umklapp processes.
The exponent \(c\) finally reaches \(c = 0.94\) with an increase in \(N\), as shown in Fig.~\ref{fig:exponent}.
This increase in the exponent implies that the boundary effects for \(\kappa\) weaken as the system size \(N\) increases.
We have focused on the exponent \(c\) and thermal conductivity \(\kappa\) through numerical simulations.
The results show that the exponent \(c\) remains close to unity in the truncated UFL-\(\alpha\beta_{\rm II}\) and is nearly independent of \(\alpha\) and \(\beta\) with large \(N\).
The weak dependence of \(c\) on the nonlinear parameters is consistent with the fact that the condition for the \(\mathcal{NP}\) symmetry does not depend on the strength of the nonlinearities.
These results support a close relationship between the suppression of umklapp processes and ballistic transport in the UFL.
By contrast, the magnitude of \(\kappa\) strongly depends on \(\alpha\) and \(\beta\).
This dependence can be attributed to the strong variation in the phonon group velocity with \(\alpha\) and \(\beta\), particularly in the regime \(\alpha \gg \beta\).
%

\section{Comparison with the other UFLs}
In previous studies~\cite{yoshimura2022,ONO2025135014}, it has been shown that UFL-\(\beta\) supports ballistic transport.
In UFL-\(\alpha\beta_{\rm I}\), umklapp processes do not occur, and the exponent \(c\) is smaller than that of UFL-\(\alpha\beta_{\rm II}\).
Here, we discuss the difference between UFL-\(\alpha\beta_{\rm II}\) and the other UFLs.
\subsection{Comparison with UFL-\(\beta\)}
The exponent \(c\) in Eq.~\eqref{eq:sizedependence} for UFL-\(\beta\) is nearly the same as that for UFL-\(\alpha\beta_{\rm II}\) except for \((\alpha, \beta) = (0.1, 0.01)\).
By contrast, the dispersion relations differ significantly.
The dispersion relation of UFL-\(\beta\) is given by \begin{equation}
     \omega(K) = \sqrt{\omega_K^2 + \frac{3}{2}\pi\beta A_0^2\left(\pi - |K|\right)}
\end{equation}
for \(|K|\in[0,\pi]\)~\cite{yoshimura2022}.
The bandwidth and phonon group velocity of UFL-\(\beta\) depend on the magnitude of \(\beta\).
In UFL-\(\alpha\beta_{\rm II}\), the dispersion relation depends on both \(\alpha\) and \(\beta\), especially on their relative strengths.
As shown in the case \((\alpha, \beta) = (0.1, 0.01)\), the phonon group velocity is significantly reduced when the cubic nonlinearity \(\alpha\) is much stronger than the quartic nonlinearity \(\beta\).
\subsection{Comparison with UFL-\(\alpha\beta_{\rm I}\)}
Ballistic transport is more robust to truncation in UFL-\(\alpha\beta_{\rm II}\) than in UFL-\(\alpha\beta_{\rm I}\).
The exponent \(c\) increases from \(c=0.85\) for UFL-\(\alpha\beta_{\rm I}\)~\cite{ONO2025135014} to \(c = 0.94\)-\(0.99\) for UFL-\(\alpha\beta_{\rm II}\).
This difference can be attributed to the difference in the decay rate of the coupling coefficients in the cubic nonlinear potentials.
In the thermodynamic limit, the cubic coupling coefficients decay as  \(1/r\) in UFL-\(\alpha\beta_{\rm I}\) and \(1/r^2\) in UFL-\(\alpha\beta_{\rm II}\).
Consequently, the truncation has a stronger effect on the cubic interaction in UFL-\(\alpha\beta_{\rm I}\), leading to a larger deviation from the \(\mathcal{NP}\) symmetry.
Therefore, umklapp processes are expected to be less strongly suppressed in the truncated UFL-\(\alpha\beta_{\rm I}\) than in the truncated UFL-\(\alpha\beta_{\rm II}\).
\section{Conclusion}
In this paper, we proposed a new type of UFL with cubic nonlinearity.
A UFL is a one-dimensional nonlinear lattice with \(\mathcal{NP}\) symmetry.
The \(\mathcal{NP}\) symmetry can be defined in the Fourier space, and the umklapp processes are suppressed.
The dispersion relation of UFL-\(\alpha\beta_{\rm II}\) was derived analytically by assuming an approximate single-mode solution.
The effect of cubic nonlinearity appears as the term \(\alpha^2/\beta\) in the dispersion relation.
A nonequilibrium numerical simulation was performed to compute the size dependence of the thermal conductivity of UFL-\(\alpha\beta_{\rm II}\).
As a result, ballistic transport was observed in the truncated UFL-\(\alpha\beta_{\rm II}\) regardless of the strength of the nonlinearities.
However, in the regime of strong cubic nonlinearity \((\alpha, \beta) = (0.1, 0.01)\), phonons hardly appear to propagate in the truncated UFL-\(\alpha\beta_{\rm II}\).
\section*{Acknowledgments}
The authors would like to thank Prof. K. Yoshimura (Tottori University, Japan) for fruitful discussions.
H. O. was supported by JST SPRING, Grant Number JPMJSP2138.
Y. D. was supported by a Grant-in-Aid for Scientific Research (C) (24K14978) from the Japan Society for the Promotion of Science (JSPS).
\appendix
\section{\(\mathcal{NP}\) symmetry in cubic nonlinear potential of UFL-\(\alpha\beta_{\rm II}\)}\label{app:A}
The cubic nonlinear potential of UFL-\(\alpha\beta_{\rm II}\) satisfies the \(\mathcal{NP}\) symmetric condition.
In this appendix, we demonstrate that when \(a_r\) is given by Eq.~\eqref{eq:ar}, the \(\mathcal{NP}\) symmetry conditions are satisfied.
Consider the cubic nonlinear potential \(\Phi_{\mathrm{3rd}}(\bm{q})\), defined as\begin{equation}
    \Phi_{\mathrm{3rd}}(\bm{q}) = \sum_{n=1}^{N}\sum_{r=1}^{N/2}\frac{1}{3}d_{r}\left[q_{n+r} - (-1)^r q_{n}\right]^3, \label{eq:appA_cubicnonlinear}
\end{equation}
where \(d_r\in\mathbb{R}, ~\ r=1, 2,\ldots, N/2\).
By substituting Eq.~\eqref{eq:fourier_q} into Eq.~\eqref{eq:appA_cubicnonlinear}, we obtain
\begin{align}
    \Phi_{\mathrm{3rd}}(\bm{Q}) = &\frac{8}{3\sqrt{N}}\sum_{k_1, k_2, k_3 \in \mathcal{K}} Q_{k_1} Q_{k_2} Q_{k_3} \mathcal{C}_{k_1, k_2, k_3}(\bm{d})\Delta(k_1 + k_2 + k_3) \notag \\
    +&\frac{8}{3\sqrt{N}}\sum_{k_1, k_2, k_3 \in \mathcal{K}} Q_{k_1} Q_{k_2} Q_{k_3} \mathcal{C}_{k_1, k_2, k_3}(\bm{d})\Delta(k_1 + k_2 + k_3\pm N), \label{eq:appA_cubicfourier}
\end{align}
where \(\bm{d} = (d_1, d_2, \ldots, d_{N/2})\).
\begin{align}
    \mathcal{C}_{k_1, k_2, k_3}(\bm{d}) =& \sum_{r=1}^{N/4} d_{2r-1} c_{(2r-1)k_1}c_{(2r-1)k_2}c_{(2r-1)k_3}\mathrm{e}^{\mathrm{i}\frac{k_1+k_2+k_3}{N}\pi} \notag \\
    +& \mathrm{i} \sum_{r=1}^{N/4} d_{2r} s_{2rk_1}s_{2rk_2}s_{2rk_3}. \label{eq:Dcoeff} 
\end{align}
The second term on the RHS of Eq.~\eqref{eq:appA_cubicfourier} violates the \(\mathcal{NP}\) symmetry and generates umklapp processes.
In the following discussion, we prove that \(\Phi_{\mathrm{3rd}}(\bm{Q})\) satisfies the \(\mathcal{NP}\) symmetry condition when \(d_{r} \equiv a_{r}, ~\ r=1,2,\ldots, N/2\).
First, we consider the finite \(N\) case.
Define the sets \(\mathcal{S}, \mathcal{S}_{+}\), and \(\mathcal{S}_1\) as follows: \begin{align}
    &\mathcal{S} = \left\{(k_1, k_2, k_3)\in \mathbb{Z}^3| k_1, k_2, k_3 \in \mathcal{K}, ~\ k_1 + k_2 + k_3 = \pm N\right\}, \\
    &\mathcal{S}_{+} = \left\{(k_1, k_2, k_3)\in \mathbb{Z}^3| k_1, k_2, k_3 \in \mathcal{K}_{+}, ~\ k_1 + k_2 + k_3 = N\right\}, \\
    &\mathcal{S}_1 = \left\{(l+1, N/2-l, N/2-1)\in \mathbb{Z}^{3} | l \in \mathbb{N}, ~\ 1 \leq l \leq N/4-1 \right\},
\end{align} 
where \(\mathcal{K}_{+} = \left\{0, 1,\ldots, N/2\right\}\).
Note that \(\mathcal{S}_{+} \subset \mathcal{S}\) and \(\mathcal{S}_1 \subset \mathcal{S}_{+}\). 
The main theorem for a finite \(N\) is as follows:
\begin{thm}\label{thm1}
Let \((k_1, k_2, k_3) \in \mathcal{S}\).
Then, \(\forall (k_1, k_2, k_3)\in \mathcal{S}\), \(d_{r} \equiv a_{r}, r = 1,2,\ldots, N/2\) is a solution to the equation 
\begin{align}
    &\sum_{r=1}^{N/4} d_{2r-1} c_{(2r-1)k_1}c_{(2r-1)k_2}c_{(2r-1)k_3}\mathrm{e}^{\mathrm{i}\frac{k_1+k_2+k_3}{N}\pi} = 0 \label{eq:appA_condition_odd}, \\
    &\sum_{r=1}^{N/4} d_{2r} s_{2rk_1}s_{2rk_2}s_{2rk_3} = 0. \label{eq:appA_condition_even}
\end{align} 
\end{thm}
Before proving Theorem~\ref{thm1}, we present the following five lemmas:
\begin{lem}\label{lem1}
Eqs.~\eqref{eq:appA_condition_odd} and \eqref{eq:appA_condition_even} are invariant under the map \(\mathcal{T}_{\mathrm{inv}}: (k_1, k_2, k_3) \rightarrow (-k_1, -k_2, -k_3)\).
\end{lem}
\begin{proof}
For any \(r, i \in \mathbb{Z}\), \(c_{(2r-1)i} = c_{(2r-1)(-i)}\) and \(s_{2ri} = -s_{2r(-i)}\) hold.
Therefore, the left-hand side (LHS) of Eq.~\eqref{eq:appA_condition_odd} is invariant for the map \(\mathcal{T}_{\mathrm{inv}}\).
The LHS of Eq.~\eqref{eq:appA_condition_even} also changes its sign only according to the map \(\mathcal{T}_{\mathrm{inv}}\).

\end{proof}
Lemma~\ref{lem1} ensures that it is sufficient to consider Eqs.~\eqref{eq:appA_condition_odd} and \eqref{eq:appA_condition_even} \(\forall (k_1, k_2, k_3) \in \mathcal{S}_{+}\).
\begin{lem}\label{lem2}
Suppose \((k_1, k_2, k_3)\in\mathcal{S}_{1}\).
Then, Eq.~\eqref{eq:appA_condition_odd} has a nontrivial solution, expressed as
\begin{equation}
    d_{2r-1} = w_{2r-1}d_{1},
\end{equation}
where \(w_{2r-1}, r=1,2,\ldots, N/4\) are real constants.
\end{lem}
\begin{proof}
For \(\forall (k_1, k_2, k_3)\in\mathcal{S}_{1}\), Eq.~\eqref{eq:appA_condition_odd} can be deformed as the matrix form\begin{equation}
    M_{\mathrm{o}} A_{\mathrm{o}} \bm{d}_{\mathrm{o}} = 0, \label{eq:appA_matrixform}
\end{equation}
where \(\bm{d}_{\mathrm{o}} = (d_1, d_3, \ldots, d_{N/2-1})\). 
\(A_{\mathrm{o}}\) is an \(N/4\times N/4\) matrix with its elements as \(A_{\mathrm{o}, ij} = c_{2(i-1)(2j-1)}\).
\(M_{\mathrm{o}}\) is an \((N/4-1)\times N/4\) matrix defined as \begin{equation}
    M_{\mathrm{o}} = \begin{pmatrix}
        -1 & 2 & -1 & 0 &  &  &  & \cdots & 0 \\
        -1 & 1 & 1 & -1 & 0 &  &  & \cdots & 0 \\
        -1 & 1 & 0 & 1 & -1 & 0 &  & \cdots & 0 \\
        \vdots & \vdots & & &  &  &  & \ddots &  \\
        -1 & 1 & 0 &  &  & \cdots & 0 & 1 & -1 \\
        -1 & 1 & 0 &  &  & \cdots & 0 & 0 & 1 \\
    \end{pmatrix}.
\end{equation}
The inverse matrix of \(A_{\mathrm{o}}\) is expressed as 
\begin{equation}
    A_{\mathrm{o}}^{-1} = \frac{8}{N}\begin{pmatrix}
        \frac{1}{2}A_{\mathrm{o}, 11} & A_{\mathrm{o}, 21} & A_{\mathrm{o}, 31} & \cdots & A_{\mathrm{o}, \frac{N}{4} 1} \\
        \frac{1}{2}A_{\mathrm{o}, 12} & A_{\mathrm{o}, 22} & A_{\mathrm{o}, 32} & \cdots & A_{\mathrm{o}, \frac{N}{4} 2} \\
        \frac{1}{2}A_{\mathrm{o}, 13} & A_{\mathrm{o}, 23} & A_{\mathrm{o}, 33} & \cdots & A_{\mathrm{o}, \frac{N}{4} 3} \\
        \vdots & \vdots & \vdots & \ddots & \vdots \\
        \frac{1}{2}A_{\mathrm{o}, 1\frac{N}{4}} & A_{\mathrm{o}, 2\frac{N}{4}} & A_{\mathrm{o}, 3\frac{N}{4}} & \cdots & A_{\mathrm{o}, \frac{N}{4}\frac{N}{4}} \\
    \end{pmatrix}.
\end{equation}
Thus, \(A_{\mathrm{o}}\) is a regular matrix.
Consider the following \((N/4-1)\times (N/4-1)\) matrix \(P\):\begin{equation}
        P = \frac{4}{N} \begin{pmatrix}
        1 & 1 &  & \cdots & 1 \\
        -(N/4-2) & 2 &  & \cdots & 2 \\
        -(N/4-3) & -(N/4-3) & 3 & \cdots & 3 \\
        \vdots & \vdots &  & \ddots & \vdots \\
        -1 & -1 & \cdots & -1 & N/4-1 \\
    \end{pmatrix}.
\end{equation}
\(P\) can be transformed as\begin{equation}
    \begin{pmatrix}
                1 & 1 & 1 & \cdots & 1 \\
        0 & N/4 & N/4 & \cdots & N/4 \\
        0 & 0 & N/4 & \cdots & N/4 \\
        \vdots & \vdots &  & \ddots & \vdots \\
        0 & 0 & \cdots & 0 & N/4 \\
    \end{pmatrix}
\end{equation}
by adding \(i\) times row 1 to row \((N/4-i)\), \(i = 1, 2,3,\ldots, N/4-2\).
Thus, \(P\) is a regular matrix.
By applying \(P\) to \(M_{\mathrm{o}}\), Eq.~\eqref{eq:appA_matrixform} is deformed as follows:\begin{equation}
    P M_{\mathrm{o}} A_{\mathrm{o}} \bm{d}_{\mathrm{o}} = 0, \label{eq:appA_matrixform2}
\end{equation}
where \begin{equation}
    P M_{\mathrm{o}} = \begin{pmatrix}
        F_{N/4}(1) & 1 & 0 & \cdots & 0 \\
        F_{N/4}(2) & 0 & 1 & \cdots & 0 \\
        \vdots & \vdots &  & \ddots & \vdots \\
        F_{N/4}(N/4-1) & 0 & 0 & \cdots & 1 \\
    \end{pmatrix}, \label{eq:appB_rankofM}
\end{equation}
and \(F_{N/4}(v) = -1 + 4v/N, ~\ v\in\mathbb{Z}\).
Eq.~\eqref{eq:appB_rankofM} implies that the rank of \(M_{\mathrm{o}}\) is \(N/4-1\) because \(P\) is a regular matrix.
The ranks of the matrices \(A_{\mathrm{o}}\) and \(M_{\mathrm{o}}\) are \(N/4\) and \(N/4-1\), respectively, and Eq.~\eqref{eq:appA_condition_odd} is an \(N/4-1\) linearly independent equations \(\forall (k_1, k_2, k_3)\in\mathcal{S}_{1}\).
The number of unknown variables \(d_{2r-1}\) is \(N/4\).
Therefore, \(d_{2r-1}, r=2, 3,\ldots, N/4\) can be expressed in a nontrivial form by using \(d_1\) and \(w_{2r-1}, r=2,3,\ldots, N/4\):
\begin{equation}
    d_{2r-1} = w_{2r-1} d_{1}. \label{eq:appA_nontrivial}
\end{equation}
\end{proof}
\begin{lem}\label{lem5}
    Suppose that \(d_{1} = 1\).
    The explicit expression of \(d_{2r-1}, ~\ r=1,2,\ldots, N/4\) is given as\begin{equation}
        d_{2r-1} = \frac{\sin^2 \frac{\pi}{N}}{\sin^2 \frac{(2r-1)\pi}{N}}.
    \end{equation}
\end{lem}
\begin{proof}
    We introduce the \(N/4\)-vector \(\bm{D}_{\mathrm{o}}\) as \begin{equation}
        \bm{D}_{\mathrm{o}} = (D_1, D_3, \ldots, D_{N/2-1}) = A_{\mathrm{o}}\bm{d}_{\mathrm{o}}.
    \end{equation}
    Eq.~\eqref{eq:appA_matrixform2} is rewritten as \begin{equation}
        P M_{\mathrm{o}} \bm{D} = 0. \label{eq:appA_lem5_2}   
    \end{equation}
    Eq.~\eqref{eq:appA_lem5_2} gives the relation \begin{equation}
        D_{2n-1} = -F_{N/4}(n-1) D_1, \quad \left(n=2,3,\ldots, N/4\right)
    \end{equation}
    and \(\bm{D}\) reduces to \begin{equation}
        \bm{D} = D_1\left[1, -F_{N/4}(1), -F_{N/4}(2),\ldots, -F_{N/4}(N/4-1)\right].
    \end{equation}
    \(A_{\mathrm{o}}\) is a regular matrix, and \(\bm{d}_{\mathrm{o}}\) is represented as follows:\begin{align}
        &\bm{d}_{\mathrm{o}} \notag \\
        =& A_{\mathrm{o}}^{-1}\bm{D} \notag \\
        =& \frac{8 D_1}{N}\begin{pmatrix}
        \frac{1}{2}A_{\mathrm{o}, 11} & A_{\mathrm{o}, 21} & A_{\mathrm{o}, 31} & \cdots & A_{\mathrm{o}, \frac{N}{4} 1} \\
        \frac{1}{2}A_{\mathrm{o}, 12} & A_{\mathrm{o}, 22} & A_{\mathrm{o}, 32} & \cdots & A_{\mathrm{o}, \frac{N}{4} 2} \\
        \frac{1}{2}A_{\mathrm{o}, 13} & A_{\mathrm{o}, 23} & A_{\mathrm{o}, 33} & \cdots & A_{\mathrm{o}, \frac{N}{4} 3} \\
        \vdots & \vdots & \vdots & \ddots & \vdots \\
        \frac{1}{2}A_{\mathrm{o}, 1\frac{N}{4}} & A_{\mathrm{o}, 2\frac{N}{4}} & A_{\mathrm{o}, 3\frac{N}{4}} & \cdots & A_{\mathrm{o}, \frac{N}{4}\frac{N}{4}} \\
    \end{pmatrix}\begin{bmatrix}
        1 \\
        -F_{N/4}(1) \\
        -F_{N/4}(2) \\
        \vdots \\
        -F_{N/4}(N/4-1) \\
    \end{bmatrix}.
    \end{align}
    \(d_{2r-1}, ~\ r=1,2,3,\ldots, N/4\) is obtained as\begin{align}
        d_{2r-1} =& \frac{8 D_{1}}{N}\left[\frac{1}{2}A_{\mathrm{o}, 1r} - \sum_{i=1}^{N/4-1}A_{\mathrm{o}, i+1,r}F_{N/4}(i)\right] \notag \\
        =&  \frac{8 D_{1}}{N}\left[\frac{1}{2} - \sum_{i=1}^{N/4-1} \cos \frac{2\pi i (2r-1)}{N} F_{N/4}(i)\right] \notag \\
        =& \frac{8 D_1}{N^2} \frac{1}{\sin^2 \frac{(2r-1)\pi}{N}},
    \end{align}
    where the following formulas are used:
    \begin{align}
        &\sum_{r=1}^{R} \cos \theta r = \frac{\sin \left(R + \frac{1}{2}\right)\theta}{2\sin \frac{\theta}{2}} - \frac{1}{2}, ~\ \theta\in\mathbb{R}, \\
        &\sum_{r=1}^{R} r\cos \theta r = \frac{(R+1)\cos R\theta - R\cos (R+1)\theta - 1}{4\sin^2 \frac{\theta}{2}}, ~\ \theta\in\mathbb{R}.
    \end{align}
    \(w_{2r-1}, ~\ r=2,3,\ldots, N/4\) is obtained as
    \begin{equation}
        w_{2r-1} = \frac{d_{2r-1}}{d_1} = \frac{\sin^2 \frac{\pi}{N}}{\sin^2 \frac{(2r-1)\pi}{N}}.
    \end{equation}
    Therefore, assuming \(d_1 = 1\), we finally obtain the explicit expression of \(d_{2r-1}, ~\ r=1,2,\ldots, N/4\) as \begin{equation}
        d_{2r-1} = \frac{\sin^2 \frac{\pi}{N}}{\sin^2 \frac{(2r-1)\pi}{N}}.
    \end{equation}
\end{proof}
\begin{lem}\label{lem3}
    Suppose \((k_1, k_2, k_3)\in \mathcal{S}_{+}\).
    The nontrivial solution Eq.~\eqref{eq:appA_nontrivial} satisfies the other equations.
\end{lem}
\begin{proof}
By substituting the nontrivial solution~\eqref{eq:appA_nontrivial} into Eq.~\eqref{eq:appA_matrixform2}, we obtain \begin{equation}
    \sum_{r=1}^{N/4}\left[F_{N/4}(v) + c_{2v(2r-1)}\right]w_{2r-1} = 0. \label{eq:appA_relation}
\end{equation}
Note that \(A_{\mathrm{o}, 1j} = 1\).
Any element of \(\mathcal{S}_{+}\) can be represented as \((\chi_1 + \chi_2, N/2-\chi_1, N/2-\chi_2)\), where \(\chi_1, \chi_2 \in \mathbb{Z}\), \(0 \leq \chi_1, \chi_2, \chi_1 + \chi_2 \leq N/2\).
Then, by using the relation~\eqref{eq:appA_relation}, the LHS of Eq.~\eqref{eq:appA_condition_odd} is deformed as follows:\begin{align}
    &\sum_{r=1}^{N/4} a_{2r-1} c_{(2r-1)k_1}c_{(2r-1)k_2}c_{(2r-1)k_3} \notag \\
    =& \frac{d_1}{4} \sum_{r=1}^{N/4}w_{2r-1} \left[-1 -c_{2(2r-1)(\chi_1 + \chi_2)} + c_{2(2r-1)\chi_1} + c_{2(2r-1)\chi_2} \right] \notag \\
    =& \frac{d_1}{4} \sum_{r=1}^{N/4}w_{2r-1} \left[F_{N/4}(0) + F_{N/4}(\chi_1 + \chi_2) - F_{N/4}(\chi_1) - F_{N/4}(\chi_2) \right] = 0.
\end{align}
\end{proof}
\begin{lem}\label{lem4}
    Suppose \((k_1, k_2, k_3) \in \mathcal{S}_{1}\).
    Eq.~\eqref{eq:appA_condition_even} has only a trivial solution \(d_{2r} \equiv 0, r=1,2,\ldots, N/4\).
\end{lem}
\begin{proof}
    For \(\forall (k_1, k_2, k_3) \in \mathcal{S}_{1}\), Eq.~\eqref{eq:appA_condition_even} can be deformed into a matrix form as
    \begin{align}
        M_{\mathrm{e}} A_{\mathrm{e}} \bm{d}_{\mathrm{e}} = 0,
    \end{align}
    where \(\bm{d}_{\mathrm{e}} = (d_{2}, d_{4}, \ldots, d_{N/2-2})\).
    Note that \(d_{N/2}\) is not included in \(\bm{d}_{\mathrm{e}}\).
    \(A_{\mathrm{e}}\) is an \((N/4-1)\times (N/4-1)\) matrix with its elements as \(A_{\mathrm{e}, ij} = s_{4ij}\).
    \(M_{\mathrm{e}}\) is an \((N/4-1)\times (N/4-1)\) matrix defined by \begin{equation}
        M_{\mathrm{e}} = \begin{pmatrix}
        -2 & 1 & 0 & 0 & \ldots & 0 & 0 \\
        -1 & -1 & 1 & 0 & \ldots & 0 & 0 \\
        -1 & 0 & -1 & 1 & \ldots & 0 & 0 \\
        \vdots & \vdots & \vdots & \vdots & \ddots  & \vdots & \vdots \\
        -1 & 0 & 0 & 0 & \ldots & -1 & 1 \\
        -1 & 0 & 0 & 0 & \ldots & 0 & -1 \\
        \end{pmatrix}.
    \end{equation}
    The inverse matrix of \(A_{\mathrm{e}}\) is a scalar multiple of \(A_{\mathrm{e}}\). 
    This implies that \(A_{\mathrm{e}}\) is a regular matrix.
    Furthermore, \(M_{\mathrm{e}}\) can be transformed into
    \begin{equation}
        M_{\mathrm{e}} = 
        \begin{pmatrix}
        -N/4 & 0 & 0 &  \ldots  & 0 & 0 \\
        -N/4+2 & -1 & 0 & \ldots  & 0 & 0 \\
        -N/4+3 & 0 & -1 & \ldots  & 0 & 0 \\
        \vdots & \vdots & \vdots & \ddots & \vdots & \vdots \\
        -2 & 0 & 0 & \ldots  & -1 & 0 \\
        -1 & 0 & 0 & \ldots  & 0 & -1 \\
        \end{pmatrix} \label{eq:appA_Meven_reg}
    \end{equation}
    by adding row \(N/4-1\) to row \((N/4-2)\), row \((N/4-2)\) to row \((N/4-3)\), and so on, down to row \(1\).
    Eq.~\eqref{eq:appA_Meven_reg} also ensures that \(M_{\mathrm{e}}\) is a regular matrix.
    Therefore, \(M_{\mathrm{e}} A_{\mathrm{e}}\) is a regular matrix and Eq.~\eqref{eq:appA_condition_even} has only a trivial solution.
\end{proof}
Next, we prove Theorem~\ref{thm1}.\begin{proof}
    It is guaranteed that Eq.~\eqref{eq:appA_condition_odd} with \(\forall (k_1, k_2, k_3)\in\mathcal{S}_{1}\) has a nontrivial solution\begin{equation}
        d_{2r-1} = \frac{\sin^2 \frac{\pi}{N}}{\sin^2 \frac{(2r-1)\pi}{N}}
    \end{equation} from Lemma~\ref{lem2} and Lemma~\ref{lem5}.
    This explicit solution also holds for \(\mathcal{S}_{+}\) from Lemma~\ref{lem3}.
    Moreover, from Lemma~\ref{lem4}, Eq.~\eqref{eq:appA_condition_even} has only a trivial solution.
    Therefore, \(d_{r} \equiv a_r,~\ r=1,2,\ldots, N/2\) is a solution to Eqs.~\eqref{eq:appA_condition_odd} and \eqref{eq:appA_condition_even}.
\end{proof}
Next, we consider the thermodynamic limit \(N\rightarrow \infty\).
\begin{thm}
    Define \(K_i\) as \(K_i = \pi k_i/N, ~\ i = 1,2,3\).
    Suppose that \(K_1+K_2+K_3= \pm\pi\) and \(K_1, K_2, K_3\in[-\pi/2, \pi/2]\).
    Then, the following equation holds:\begin{equation}
        \sum_{r=1}^{\infty} \frac{1}{(2r-1)^2} \cos (2r-1)K_1 \cos (2r-1)K_2 \cos(2r-1)K_3 = 0. \label{eq:term_inf}
    \end{equation}
\end{thm}
\begin{proof}
    The component of Eq.~\eqref{eq:term_inf} is deformed as follows:\begin{align}
        &\cos (2r-1)K_1 \cos (2r-1)K_2 \cos(2r-1)K_3 \notag \\
        = &-\frac{1}{4}\left(
            1 + \cos 2(2r-1)K_1 + \cos 2(2r-1)K_2 + \cos 2(2r-1)K_3
        \right).
    \end{align}
    Using the following formulas:
    \begin{align}
        &\sum_{r=1}^{\infty} \frac{\cos \theta(2r-1)}{(2r-1)^2} = \frac{\pi^2}{8} - \frac{\pi}{4}|\theta - 2k_0 \pi|, ~\ \theta\in[(2k_0-1)\pi, (2k_0+1)\pi], k_0\in\mathbb{N}, \label{appA:sum} \\
        &\sum_{r=1}^{\infty} \frac{1}{(2r-1)^2} = \frac{\pi^2}{8}, \label{appA:sum2}
    \end{align}
    the LHS in Eq.~\eqref{eq:term_inf} reduces to\begin{align}
        -\frac{1}{4}\sum_{r=1}^{\infty} \frac{1}{(2r-1)^2}\left[1 + \cos 2(2r-1)K_1 + \cos 2(2r-1)K_2 + \cos 2(2r-1)K_3\right] = 0.
    \end{align}
\end{proof}
\section{Local Lipschitz continuity of UFL-\(\alpha\beta_{\rm II}\)}\label{app:B}
We prove that the equations of motion Eqs.~\eqref{eq:eom_fn_p} and \eqref{eq:eom_fn_q} are locally Lipschitz continuous.
\begin{thm}\label{thm3}
The RHSs of Eqs.~\eqref{eq:eom_fn_p} and \eqref{eq:eom_fn_q} satisfy the condition for local Lipschitz continuity.
\end{thm}
\begin{proof}
    Let \(\bm{z} = (\bm{q}, \bm{p}) \in \Omega\), and choose \(M > 0\) such that \(||\bm{q}||_{\infty}, ||\bm{p}||_{\infty} \leq M\).
    Consider a set \(\mathcal{Z}_m = \left\{\delta \bm{z} = (\delta\bm{q}, \delta\bm{p}); ||\delta \bm{z}||_{\Omega} = m\right\}\) with a small \(m\) with \(M > m > 0\) such that \(\bm{z} + \delta \bm{z} \in \Omega\), where \(\delta\bm{q} = \left\{\delta q_n\right\}_{n\in\mathbb{Z}}\) and \(\delta\bm{p} = \left\{\delta p_n\right\}_{n\in\mathbb{Z}}\).
    Then, we show that there exists an \(L_{M}\) such that\begin{equation}
        ||G(\bm{z} + \delta \bm{z}) - G(\bm{z})||_{\Omega} \leq L_M ||\delta \bm{z}||_{\Omega},\label{eq:apb_Lipschitz}
    \end{equation}
    where \(G\) is the operator defined as \begin{equation}
        \left[G(\bm{z})\right]_{n} = \begin{pmatrix}
            p_n \\
            H_{\mathrm{L}}(\bm{q})_n + H_{\mathrm{3rd}}(\bm{q})_n + H_{\mathrm{4th}}(\bm{q})_n
        \end{pmatrix},
    \end{equation}
    \begin{align}
        H_{\mathrm{L}}(\bm{q})_n &= q_{n+1} - 2q_n + q_{n-1}, \\
        H_{\mathrm{3rd}}(\bm{q})_n &= \alpha\sum_{r=1}^{\infty} \frac{1 - (-1)^r}{2r^2} \left\{(-1)^r\left[q_{n+r} - (-1)^rq_{n}\right]^2 - \left[q_{n} - (-1)^r q_{n-r}\right]^2 \right\}, \\
        H_{\mathrm{4th}}(\bm{q})_n &= \beta\sum_{r=1}^{\infty} \frac{1}{r^2} \left\{(-1)^r\left[q_{n+r} - (-1)^rq_{n}\right]^3 - \left[q_{n} - (-1)^r q_{n-r}\right]^3 \right\}.
    \end{align}
    \(\left[G(\bm{z})\right]_{n}\) converges with respect to an arbitrary \(\bm{z} \in \Omega\).
    Therefore, the vector field is well defined in \(\Omega\).
    The LHS of Eq.~\eqref{eq:apb_Lipschitz} is deformed as follows:\begin{align}
         ||G(\bm{z} + \delta \bm{z}) - G(\bm{z})||_{\Omega} \leq &||\delta \bm{p}||_{\infty} \notag \\
          + &||H_{\mathrm{L}}(\bm{q} + \delta \bm{q})_n - H_{\mathrm{L}}(\bm{q})_n||_{\infty} \notag \\
          + &||H_{\mathrm{3rd}}(\bm{q} + \delta \bm{q})_n - H_{\mathrm{3rd}}(\bm{q})_n||_{\infty} \notag \\
          + &||H_{\mathrm{4th}}(\bm{q} + \delta \bm{q})_n - H_{\mathrm{4th}}(\bm{q})_n||_{\infty}. \label{eq:appB_deformed}
    \end{align}
    In the following discussion, we introduce the new variables \(R_{n}, h_{n}, ~\ n\in\mathbb{Z}\) and define \(R_{n}:= q_{n} - (-1)^{r}q_{n-r}\), \(h_{n}:= \delta q_{n} - (-1)^r\delta q_{n-r}\).
    Note that \(|R_{n}| \leq 2M\) and \(|h_{n}| \leq 2m\).
    The last three terms in the RHS of Eq.~\eqref{eq:appB_deformed} are evaluated as follows: \begin{align}
        ||H_{\mathrm{L}}(\bm{q} + \delta \bm{q})_n - H_{\mathrm{L}}(\bm{q})_n||_{\infty} = \sup_{n\in\mathbb{Z}}\left|\delta q_{n+1} - 2\delta q_{n} + \delta q_{n-1}\right| \leq 4m,
    \end{align}
    \begin{align}
        &||H_{\mathrm{3rd}}(\bm{q} + \delta \bm{q})_n - H_{\mathrm{3rd}}(\bm{q})_n||_{\infty} \notag \\
        \leq&\alpha\sum_{r=1}^{\infty}\frac{1-(-1)^r}{2r^2}\sup_{n\in\mathbb{Z}}\left|h_{n+r}^2 + 2h_{n+r} R_{n+r}\right| \notag \\
         +&\alpha\sum_{r=1}^{\infty}\frac{1-(-1)^r}{2r^2}\sup_{n\in\mathbb{Z}}\left|h_{n}^2 + 2h_nR_n\right| \notag \\
        \leq &8\alpha\sum_{r=1}^{\infty} \frac{1 - (-1)^r}{2r^2}\cdot 3Mm = 3\alpha\pi^2 M m,
    \end{align}
    where we use the formula \begin{equation}
        \sum_{r=1}^{\infty} \frac{1}{(2r-1)^2} = \frac{\pi^2}{8}
    \end{equation} 
    and the inequality \(m^2 + 2mM \leq 3Mm\).
    \begin{align}
        &||H_{\mathrm{4th}}(\bm{q} + \delta \bm{q})_n - H_{\mathrm{4th}}(\bm{q})_n||_{\infty} \notag \\
        \leq& \beta\sum_{r=1}^{\infty}\frac{1}{r^2}\sup_{n\in\mathbb{Z}}\left|h_{n+r}^3 + 3h_{n+r}^2R_{n+r} + 3h_{n+r}R_{n+r}^2\right| \notag \\
        +& \beta\sum_{r=1}^{\infty}\frac{1}{r^2}\sup_{n\in\mathbb{Z}}\left|h_{n}^3 + 3h_{n}^2R_{n} + 3h_{n}R_{n}^2\right| \notag \\
        \leq& 16\beta \sum_{r=1}^{\infty} \frac{1}{r^2}\cdot 9M^2m = 24\beta \pi^2 M^2m,
    \end{align}
    where we use the formula \begin{equation}
        \sum_{r=1}^{\infty} \frac{1}{r^2} = \frac{\pi^2}{6}
    \end{equation} 
    and the inequality \(m^3 + 3m^2 M + 3mM^2 \leq 9M^2 m\).
    Therefore, the LHS in Eq.~\eqref{eq:apb_Lipschitz} is evaluated as \begin{equation}
        ||G(\bm{z} + \delta \bm{z}) - G(\bm{z})||_{\Omega} \leq \left(5 + 3\alpha\pi^2 M +24\beta\pi^2 M^2\right)m.
    \end{equation}
    Considering \(||\delta\bm{z}||_{\Omega}=m\), \(L_M\) is expressed as\begin{equation}
        L_M = 5 + 3\alpha\pi^2 M +24\beta\pi^2 M^2.
    \end{equation}
\end{proof}
\section{Derivation of Eq.~\eqref{eq:eom_fn_mode}}\label{app:C}
Substituting Eq.~\eqref{eq:single_mode} into Eq.~\eqref{eq:eom_fn_ufl}, Eq.~\eqref{eq:eom_fn_ufl} can be rewritten as follows:
\begin{align}
    \ddot{Q}_K \mathrm{e}^{\mathrm{i}Kn} + \ddot{Q}_{-K}\mathrm{e}^{-\mathrm{i}Kn} + \ddot{Q}_0 = -\omega_K^2 \left(Q_K\mathrm{e}^{\mathrm{i}Kn} + Q_{-K}\mathrm{e}^{-\mathrm{i}Kn}\right) - \alpha\mathfrak{A}_K - \beta\mathfrak{B}_K, \label{eq:appB_initial}
\end{align}
where \begin{align}
    &\mathfrak{A}_K \notag \\
     = &2\left(Q_K^2 \mathrm{e}^{2\mathrm{i}Kn} + Q_{-K}^2 \mathrm{e}^{-2\mathrm{i}Kn} \right) \sum_{r=1}^{\infty} \frac{1}{(2r-1)^2}\left[1 + 2\cos K(2r-1) + \cos 2K(2r-1)\right] \notag \\
    + &8Q_0 \left(Q_K \mathrm{e}^{\mathrm{i}Kn} + Q_{-K} \mathrm{e}^{-\mathrm{i}Kn} \right)\sum_{r=1}^{\infty}\frac{1}{(2r-1)^2}\left[1 + \cos K(2r-1)\right] \notag \\
    + &8Q_K Q_{-K}\sum_{r=1}^{\infty}\frac{1}{(2r-1)^2}\left[1 + \cos K(2r-1)\right]  + 8Q_0^2\sum_{r=1}^{\infty}\frac{1}{(2r-1)^2}
\end{align}
and \begin{align}
    &\mathfrak{B}_K \notag \\
     =& 2\left(Q_K^3 \mathrm{e}^{3\mathrm{i}Kn} + Q_{-K}^3 \mathrm{e}^{-3\mathrm{i}Kn}\right) \sum_{r=1}^{\infty} \frac{1}{r^2} \left[1 - 3(-1)^r \cos Kr + 3\cos 2Kr - (-1)^r \cos 3Kr\right]\notag \\
     +& 24Q_0^2 \left(Q_K \mathrm{e}^{\mathrm{i}Kn} + Q_{-K} \mathrm{e}^{-\mathrm{i}Kn}\right) \sum_{r=1}^{\infty}\frac{1}{(2r-1)^2} \left[1 + \cos K(2r-1)\right] \notag \\
     +& 6\left(Q^2_K Q_{-K} \mathrm{e}^{\mathrm{i}Kn} + Q^2_{-K} Q_{K} \mathrm{e}^{-\mathrm{i}Kn}\right) \sum_{r=1}^{\infty} \frac{1}{r^2}\left[3 - 4(-1)^r \cos Kr + \cos 2Kr\right] \notag \\
     +& 12Q_0 \left(Q^2_K \mathrm{e}^{2\mathrm{i}Kn} + Q^2_{-K} \mathrm{e}^{-2\mathrm{i}Kn}\right) \sum_{r=1}^{\infty} \frac{1}{(2r-1)^2} \left[1 + 2\cos K(2r-1) + \cos 2K(2r-1)\right] \notag \\
     +& 16Q_0^3\sum_{r=1}^{\infty} \frac{1}{(2r-1)^2} + 48Q_{K} Q_{-K} Q_0 \sum_{r=1}^{\infty} \frac{1}{(2r-1)^2} \left[1 + \cos K(2r-1)\right].
\end{align}
Using Eqs.~\eqref{appA:sum}, \eqref{appA:sum2}, and the following formulas: \begin{align}
    &\sum_{r=1}^{\infty} \frac{1}{r^2} = \frac{\pi^2}{6},  \\
    &\sum_{r=1}^{\infty} \frac{\cos \theta r}{r^2} = \frac{1}{4}\left[\theta -(2k_0 + 1)\pi\right]^2 - \frac{\pi^2}{12} ~\ \theta\in[2k_0\pi, (2k_0+2)\pi], k_0\in\mathbb{N} \\
    &\sum_{r=1}^{\infty} \frac{(-1)^{r}\cos \theta r}{r^2} =  \frac{(\theta - 2k_0\pi)^2}{4}-\frac{\pi^2}{12} ~\ \theta\in[(2k_0 -1)\pi, (2k_0 + 1)\pi], k_0\in\mathbb{N},
\end{align}
the summations in \(\mathfrak{A}_k\) and \(\mathfrak{B}_k\) are deformed as follows:
\begin{align}
    &\sum_{r=1}^{\infty} \frac{1}{(2r-1)^2}\left[1 + 2\cos K(2r-1) + \cos 2K(2r-1)\right] = 0, \\
    &\sum_{r=1}^{\infty} \frac{1}{(2r-1)^2}\left[1 + \cos K(2r-1)\right] = \frac{\pi}{4}(\pi - K), \\
    &\sum_{r=1}^{\infty} \frac{1}{r^2} \left[(-1)^r \cos 3Kr - 3\cos 2Kr + 3(-1)^r \cos Kr - 1\right] = 0, \\
    &\sum_{r=1}^{\infty} \frac{1}{r^2}\left[3 - 4(-1)^r \cos Kr + \cos 2Kr\right] = \pi(\pi - K).
\end{align}
Note that \(K\) is included in the interval \(K\in (\pi/2, \pi]\).
Therefore, \(\mathfrak{A}_K\) and \(\mathfrak{B}_K\) can be represented as follows:
\begin{align}
    \mathfrak{A}_K = & 2\pi(\pi-K)Q_0 \left(Q_K \mathrm{e}^{\mathrm{i}Kn} + Q_{-K} \mathrm{e}^{-\mathrm{i}Kn} \right) \notag \\
    +&2\pi(\pi-K) Q_K Q_{-K}  + Q_0^2\pi^2, \label{eq:appB_A} \\
    \mathfrak{B}_K  = & 6\pi(\pi - K)Q_0^2 \left(Q_K \mathrm{e}^{\mathrm{i}Kn} + Q_{-K}\mathrm{e}^{-\mathrm{i}Kn}\right) \notag \\
     +& 6\pi(\pi - K)\left(Q^2_K Q_{-K} \mathrm{e}^{\mathrm{i}Kn} + Q^2_{-K} Q_{K} \mathrm{e}^{-\mathrm{i}Kn}\right) \notag \\
     +& 2Q_0^3\pi^2 + 12\pi(\pi-K)Q_{K} Q_{-K}Q_0.\label{eq:appB_B}
\end{align}
By substituting Eqs.~\eqref{eq:appB_A} and \eqref{eq:appB_B} into Eq.~\eqref{eq:appB_initial}, we obtain Eq.~\eqref{eq:eom_fn_mode}.
%


\end{document}